\documentclass[twocolumn,astrosymb]{aastex701}

\shorttitle{GRB Discovery in the Rubin Era}
\shortauthors{}
\usepackage{amsmath}

\begin{document}

\title{Gamma-Ray Burst Discovery in the Rubin Era}

\newcommand{\lsu}{
    Department of Physics \& Astronomy, 
    Louisiana State University, 
    Baton Rouge, LA 70803, USA
}

\newcommand{\harvard}{
    Center for Astrophysics, 
    Harvard \& Smithsonian, 
    60 Garden Street, Cambridge, MA 02138-1516, USA
}

\newcommand{\unc}{
    Department of Physics and Astronomy, 
    University of North Carolina at Chapel Hill, 
    Chapel Hill, NC 27599-3255, USA
}

\newcommand{\umn}{
    School of Physics and Astronomy, 
    University of Minnesota, 
    Minneapolis, Minnesota 55455, USA
}

\newcommand{\umd}{Department of Astronomy,
University of Maryland,
College Park, MD 20742-2421, USA
}

\newcommand{\usyd}{
    Sydney Institute for Astronomy, 
    School of Physics, 
    University of Sydney, 
    Sydney, NSW 2006, Australia
}

\newcommand{\ozgrav}{
    ARC Centre of Excellence for Gravitational Wave Discovery (OzGrav), 
    Hawthorn, Victoria, 3122, Australia
}

\newcommand{\iaifi}{
    The NSF AI Institute for Artificial Intelligence and Fundamental Interactions}

\author[0000-0001-9229-8833]{Anna Tartaglia}
\affiliation{\harvard}
\email[show]{anna.tartaglia@cfa.harvard.edu}

\author[0009-0001-9222-3599]{Emily Reily}
\affiliation{\lsu}
\email{ereily2@lsu.edu} 

\author[0000-0002-2942-3379]{Eric Burns}
\affiliation{\lsu}
\email{ericburns@lsu.edu}

\author[0000-0002-5814-4061]{V. Ashley Villar}
\affiliation{\harvard}
\affiliation{\iaifi}
\email{ashleyvillar@cfa.harvard.edu}

\author[0000-0002-7876-7362]{Vikas Chand}
\affiliation{\lsu}
\email{vchand9@lsu.edu}

\author[0000-0002-8977-1498]{Igor Andreoni}
\affiliation{\unc}
\email{igor.andreoni@unc.edu}

\author[orcid=0009-0006-7990-0547]{James Freeburn}
\affiliation{\usyd}
\affiliation{\ozgrav}
\affiliation{\unc}
\email{james.freeburn@sydney.edu.au}

\author[0000-0002-9700-0036]{Brendan O'Connor}
\affiliation{\umd}
\affiliation{Joint Space-Science Institute, University of Maryland, College Park, MD 20742, USA}
\affiliation{Astrophysics Science Division, NASA Goddard Space Flight Center, 8800 Greenbelt Rd, Greenbelt, MD 20771, USA}
\email{oconnorb@umd.edu}

\author[0000-0002-8262-2924]{Michael W. Coughlin}
\affiliation{\umn}
\email{cough052@umn.edu}

\author[0000-0001-7880-2407]{Connery J. Chen}
\email{connery.chen@lsu.edu}
\affiliation{\lsu}

\begin{abstract}

Gamma-ray bursts (GRBs) are primarily identified and studied via prompt detection from high-energy monitors. Their optical counterparts—afterglows, kilonovae, and broad-line supernovae—can better characterize these events across a broader viewing angle population; however, afterglow recovery currently relies on prompt follow-up, and catalogs of these counterparts are limited overall. The Vera C. Rubin Legacy Survey of Space and Time will enable routine optical detection of GRBs and their associated thermalized events at an unprecedented scale. In this work, we estimate the expected discovery rates of three different populations of GRB systems: 1. long GRBs ($T_{90} > 2$ s) produced by collapsars, 2. long GRBs produced in compact mergers, and 3. short GRBs ($T_{90} < 2$ s) which are produced in compact mergers. We simulate the associated supernovae/kilonovae of these populations alongside their afterglows, jointly modeling thermal and nonthermal emission for the first time in an optical rates study. We predict LSST will detect the optical counterparts of $\simeq400$ collapsars per year, $\simeq3$ kilonova-short-GRBs per year, and $\simeq0.3$ merger-driven long-GRB systems per year, with the large majority recovered by their thermal supernova or kilonova emission. Of the collapsar afterglows, $\simeq12$ per year are viewed off-axis, providing the first sizable sample of orphan-afterglow candidates. These anticipated samples will enable new constraints on GRB progenitor populations and their cosmological rate evolutions.

\end{abstract}


\section{Introduction} \label{sec:intro}

Gamma-ray bursts (GRBs), short-lived bursts of high-energy radiation produced by relativistic outflows, originate from some of the most extreme events in the universe. For decades, GRBs have been divided by their duration into a bimodal population of two distinct classes \citep[][]{mazets_catalog_1981, kouveliotou_identification_1993}. Burst durations, defined by the time in which 90$\%$ of fluence is recorded ($T_{90}$), that fall under 2 seconds form the population of ``short'' gamma-ray bursts (sGRBs), while those with $T_{90}>2$ s form the ``long'' gamma-ray burst (lGRB) population.  

These subclasses have been tied to two physical GRB progenitor channels \citep{eichler_nucleosynthesis_1989, narayan_gamma-ray_1992, woosley_gamma-ray_1993}. Long/soft GRBs are attributed to the collapsar/hypernova model \citep{woosley_gamma-ray_1993, woosley_supernova_2006}, in which the collapse of a massive, rapidly rotating star produces an accretion disk with sufficient energy and rotation to generate the collimated jet outflow behind the lGRB. The propagation of this jet, along with accretion disk winds, explodes the remaining stellar envelope and generates a supernova (SN). Meanwhile, sGRBs are understood to originate from mergers of binary compact objects \citep[binary neutron star or neutron star-black hole mergers;][]{blinnikov_exploding_1984, paczynski_gamma-ray_1986, eichler_nucleosynthesis_1989, narayan_gamma-ray_1992}.

The collapsar model first saw concrete observational evidence with the discovery of SN~1998bw, a stripped-envelope broad-line SN (SN Ic-BL) co-occurring with GRB~980425 \citep[][]{galama_unusual_1998}. To date, dozens of Ic-BL SNe have coincided with lGRB detections \citep[e.g.,][]{hjorth_very_2003, rossi_grb_2026, chornock_spectroscopic_2010, schulze_grb_2014}, with a few outlier GRB-SNe displaying Ic features but not fitting the typical Ic-BL classification \citep[these outliers accompanied similarly atypical lGRBs, e.g.,][]{pian_optical_2006, greiner_very_2015}. The spectra of Ic-BL lack obvious signatures of H and He, indicating stripped-envelope progenitors. Meanwhile, broad O \textsc{i}, Ca \textsc{ii}, Si \textsc{ii} and Fe \textsc{ii} features imply ejecta velocities near or above 10$\%$ of the speed of light \citep{cano_observers_2017}. They likely originate from massive progenitor stars in the Wolf-Rayet phase \citep{smartt_progenitors_2009}, though, in the collapsar model, the GRB-producing subset requires more massive, lower-metallicity stars to retain sufficient angular momentum for jet launching \citep{woosley_supernova_2006}. Because these events trace some of the highest-mass and subsequently shortest-lived stars, they serve as a probe of star formation and initial mass functions (IMFs) in the distant universe \citep{lamb_gamma-ray_2000, lloyd-ronning_cosmological_2002}. Understanding their intrinsic rates and the conditions that produce them can thus have a significant impact on our understanding of stellar and galaxy evolution as a whole. 

Observations similarly established compact-object mergers as the canonical sGRB progenitor channel. Studies of bursts detected by the Neil Gehrels Swift Observatory (\textit{Swift}) \citep{krimm_swiftbat_2013} revealed events in a range of host galaxies and at galactic-center offsets consistent with those expected for compact binaries \citep{bloom_closing_2006, belczynski_study_2006, fong_demographics_2013, fong_short_2022, oconnor_deep_2022}, while studies of sGRB afterglow properties provided further support for this association \citep{Fong2015}. This association was confirmed by the multi-messenger detection of a binary neutron star (BNS) merger, first discovered as short GRB~170817A \citep{goldstein_ordinary_2017}, with near-simultaneous gravitational wave (GW) detection \citep{abbott_gravitational_2017, goldstein_ordinary_2017}, and finally in the optical as kilonova (KN) AT2017gfo \citep{coulter_swope_2017, abbott_multi-messenger_2017, valenti_discovery_2017}.
As BNS mergers are the best-established r-process production site \citep[][]{metzger_kilonovae_2019}, with recent analysis implicating giant magnetar flares as additional sources \citep{patel_r-process_2025}, imprecision in their rates propagates into broader understanding of chemical evolution in the universe \citep{cote_origin_2017}.

Recent GRB follow-up observations have complicated the bimodal progenitor channel scheme. Specifically, two lGRBs (GRB~211211A with a $\simeq 1$-minute duration, and GRB~230307A with $\simeq200$ seconds) were linked to photometric detections of KNe \citep{rastinejad_kilonova_2022, troja_nearby_2022, yang_lanthanide-rich_2024, levan_heavy-element_2024, gillanders_analysis_2025}. The KN AT~2023vfi, which coincided with GRB~230307A, is only the second to be spectroscopically studied \citep{levan_heavy-element_2024, gillanders_analysis_2025}. Both observations suggest that mergers play a more significant role as lGRB progenitors than previously recognized, bearing major implications for lGRB demographics and intrinsic event rates \citep[see][for a recent re-exploration of past lGRB progenitors]{levan_gamma-ray_2026}. However, more observations are needed to pinpoint their contribution to the long-burst population.

To date, GRB discovery has overwhelmingly relied on high-energy monitors such as the \textit{Fermi} Gamma-Ray Burst Monitor (GBM; \citealt{meegan_fermi_2009}), \textit{Swift} Burst Alert Telescope (BAT; \citealt{krimm_swiftbat_2013}), and the InterPlanetary Network (IPN; \citealt{hurley_interplanetary_2013}). These prompt detections are only observed from on-axis jets; however, afterglow emission from relativistic jets can become visible to observers outside the initial beaming cone as the jet decelerates and the beaming cone broadens, even when the prompt gamma-ray emission is not detected. Such events are referred to as off-axis orphan afterglows \citep{rhoads_dynamics_1999, granot_off-axis_2002}. Since the first afterglow detection \citep{van_paradijs_transient_1997}, which came decades after the discovery of cosmic GRBs \citep{klebesadel_observations_1973}, only a handful of events have been discovered via afterglow emission from wide-field synoptic surveys such as the Zwicky Transient Facility \citep{bellm_zwicky_2019, andreoni_constraining_2020, andreoni_fast-transient_2021, andreoni_very_2022, ho_cosmological_2022, perley_luminous_2024}. Of these, none are unambiguously identified as a classical off-axis orphan afterglow \citep{ho_cosmological_2022}. Consequently, our afterglow catalogs---and GRB catalogs as a whole---represent only a limited population, restricting the constraints we can place on it.

In June of 2026, the Vera C.~Rubin Observatory began the Legacy Survey of Space and Time (LSST), a 10-year optical survey of the southern sky that will expand current transient catalogs by the millions, revolutionizing the field as a whole \citep{lsst_science_collaboration_lsst_2009}. With its six-band ($ugrizy$) coverage reaching a single-visit depth of $r\simeq24.5$, and a $\simeq3$--$4$ day revisit cadence over $\simeq18{,}000\ \mathrm{deg}^2$, this survey can potentially enable routine discovery of GRBs via their optical counterparts alone. By assembling an unprecedented dataset of on- and off-axis afterglows, along with their accompanying KNe and SNe, the survey can help resolve numerous uncertainties that have shaped studies of GRBs and their associated transient properties \citep{nakar_detectability_2002, totani_orphan_2002, Lamb2018}. 

Here, we simulate LSST-like data for a realistic population of models, combining thermal (SN/KN) and nonthermal (afterglow) emission that LSST will capture in the aftermath of short and long GRBs. In Section~\ref{sec:models}, we describe the semi-analytical models and parameter distributions used to build our combined transient light curves, and detail the simulation of realistic LSST observations. We convert detection efficiencies to rates using the appropriate volumetric rates for each transient class, calibrating against Fermi-GBM detection rates in Section~\ref{sec:rates}. In Section~\ref{sec:results}, we present the expected detection rates across a range of light-curve metrics and explore demographics of recovered events. We discuss and conclude in Section~\ref{sec:conclusion}.

\begin{figure*}[htb]
    \centering
    \includegraphics[width=\linewidth]{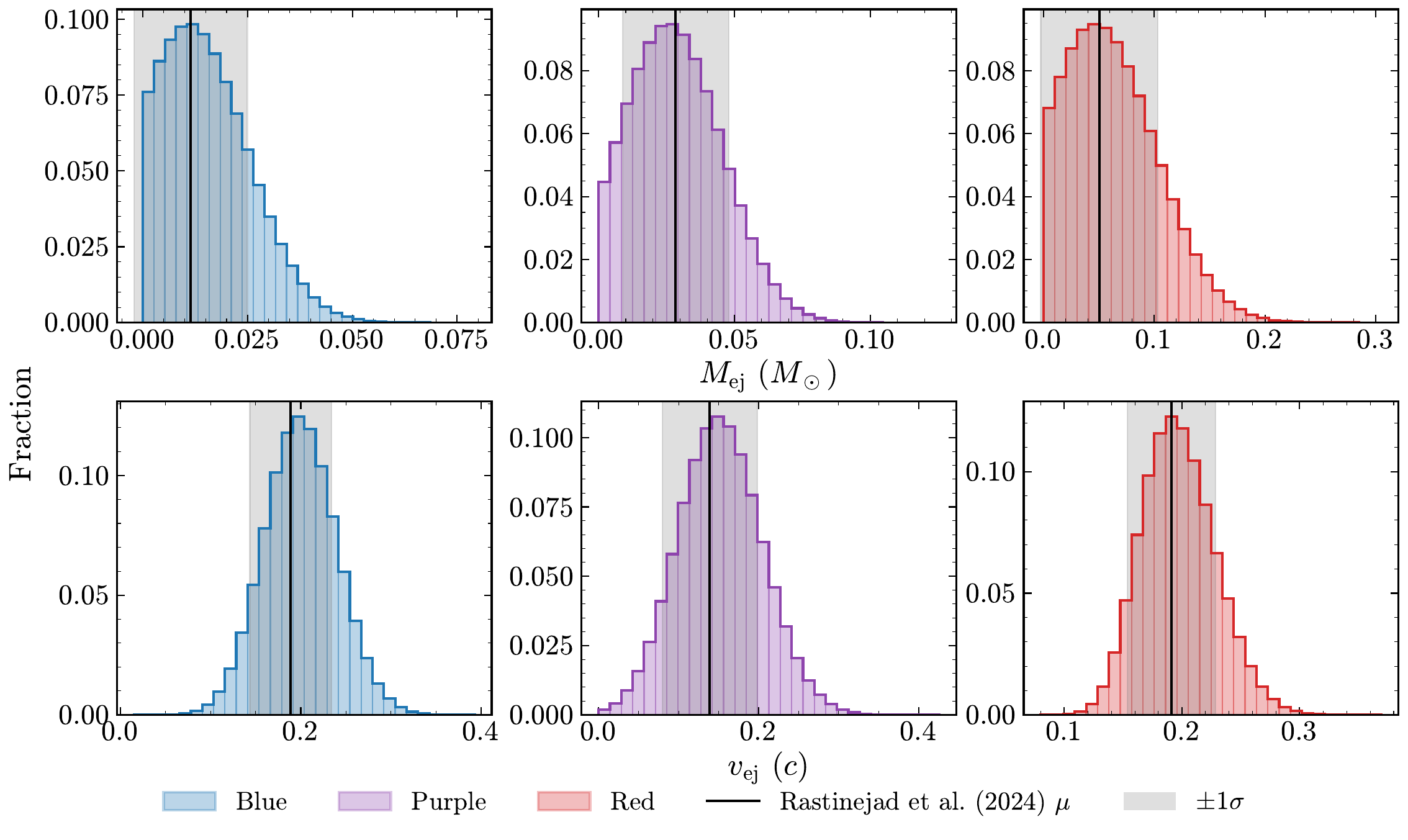}
    \caption{Injected distributions of ejecta mass ($M_{\rm ej}$) and velocity ($v_{\rm ej}$) for each ejecta component (``blue'' lanthanide-poor material, ``purple'' intermediate, and ``red'' lanthanide-rich) in our injected KN models. Each histogram shows the fraction of injected events per bin; the black line and shaded band mark the \cite{rastinejad_uniform_2024} sample mean and $\pm1\sigma$ for the GRB-associated KN population, from which the priors (truncated Gaussians) are drawn.}
    \label{fig:kn_injected}
\end{figure*}

\section{Models and Simulation}\label{sec:models}

As we are principally interested in detection rates and not characterization, we employ low-fidelity semi-analytical models to reconstruct the broad observable features of each population. As such, afterglow models use top-hat jets with a standard synchrotron spectrum.

\subsection{Modeling Kilonova Emission}\label{subsec:knmodel}

Our KN models follow the formalism described in \citet{metzger_kilonovae_2019} and used in previous KN studies \citep[e.g.,][]{villar_combined, rastinejad_uniform_2024}. Similar to other analytical transient models, the formalism describes emission from a central heating source which diffuses through a homologously expanding photosphere \citep{arnett_type_1982, chatzopoulos_generalized_2012}. As the explosion of neutron-rich material in the BNS merger triggers rapid neutron capture (r-process) nucleosynthesis, the KN is powered by the radioactive decay of this very r-process material \citep{metzger_electromagnetic_2010, metzger_kilonovae_2019}.

To reproduce the multi-component emission observed in GW170817 \citep{villar_combined, kilpatrick_electromagnetic_2017, andreoni_follow_2017, arcavi_optical_2017, cowperthwaite_electromagnetic_2017, diaz_observations_2017, hu_optical_2017, kasliwal_illuminating_2017, lipunov_master_2017, pian_spectroscopic_2017, pozanenko_grb170817a_2018, shappee_early_2017, smartt_kilonova_2017, tanvir_emergence_2017, troja_x-ray_2017, valenti_discovery_2017, coulter_swope_2017, drout_light_2017, evans_swift_2017, utsumi_j-gem_2017}, we model the ejecta in three distinct components, each assigned their own ejecta properties and described by a unique grey opacity ($\kappa$). These opacities arise from varying lanthanide fractions in different ejecta regions. This model is implemented in the Modular Open Source Fitter for Transients (\texttt{MOSFiT}) Python module \citep{guillochon_mosfit_2018, tanaka_properties_2018}. The ``blue,'' ``purple,'' and ``red'' component opacities are $\kappa = 0.5$, $3$, and $10\ \mathrm{cm^2\,g^{-1}}$, respectively; lightcurves are computed by generating one spectral energy distribution (SED) per component and linearly combining them. 

\cite{korobkin_astrophysical_2012} provides the radioactive heating rate of r-process material:
\begin{multline}
    L_\mathrm{in}(t) = 4\times10^{18}M_\mathrm{\rm ej}\times\\
    \left[0.5 - \pi^{-1}\arctan\left(\frac{t-t_0}{\sigma}\right)\right]^{1.3} \text{erg s}^{-1},
\end{multline}
where $M_\text{ej}$ refers to the r-process ejecta mass. $t_0 = 1.3 \text{ s}$ and $\sigma = 0.11 \text{ s}$ are constants. The bolometric luminosity derived from this central heating source then follows from \cite{chatzopoulos_generalized_2012}:

\begin{equation}\label{Eq:diffusion}
L_\text{bol} = \frac{2}{t_\text{d}} \times \exp{\left(\frac{-t^2}{t_\text{d}^2}\right)} \times \int_{0}^{t}{L_\text{in}\epsilon(t') \exp{\left(\frac{t'^2}{t_\text{d}^2}\right)} \frac{t'}{t_\text{d}}}dt'.
\end{equation}

Here, the diffusion time $t_\text{d} = \left( \frac{2\kappa M_\text{ej}}{\beta v_\text{ej} c}\right)^{\frac{1}{2}}$ describes the timescale of photon diffusion through the ejecta, in which $\beta=13.7$ is a geometric constant and $v_\text{ej}$ is the component ejecta velocity. 

The thermal efficiency term $\epsilon(t)$ accounts for the fact that only a fraction of the available r-process heating power actually thermalizes and drives the resulting KN \citep{barnes_radioactivity_2016}. The efficiency evolves with time as
\begin{equation}
\epsilon(t) = 0.36\left[ \exp{\left(-a t\right)} + \frac{\ln{\left(1+ 2bt^d\right)}}{2bt^d}\right],
\end{equation}
where $t$ refers to the time in days and $a$, $b$, and $d$ vary with ejecta mass and velocity. 

We treat the mass and velocity of each ejecta component as free parameters. Their distributions are informed by the KN population presented by \citet{rastinejad_uniform_2024}.  Model parameters are drawn from a multivariate Gaussian distribution constructed to reproduce the population-level distributions reported in their sample. We note that this population is biased in angular distribution, due to the selection of on-axis GRB events. Kilonova components are expected to be geometrically distinct \citep{metzger_kilonovae_2019}, with blue ejecta material concentrated towards the polar regions; this blue emission may thus be overrepresented by on-axis events. However, the underlying population remains too poorly constrained to robustly account for this bias. We plot the parameter space distributions of our sample in Figure \ref{fig:kn_injected}.

\begin{figure*}[tb]
    \centering
    \includegraphics[width=\linewidth]{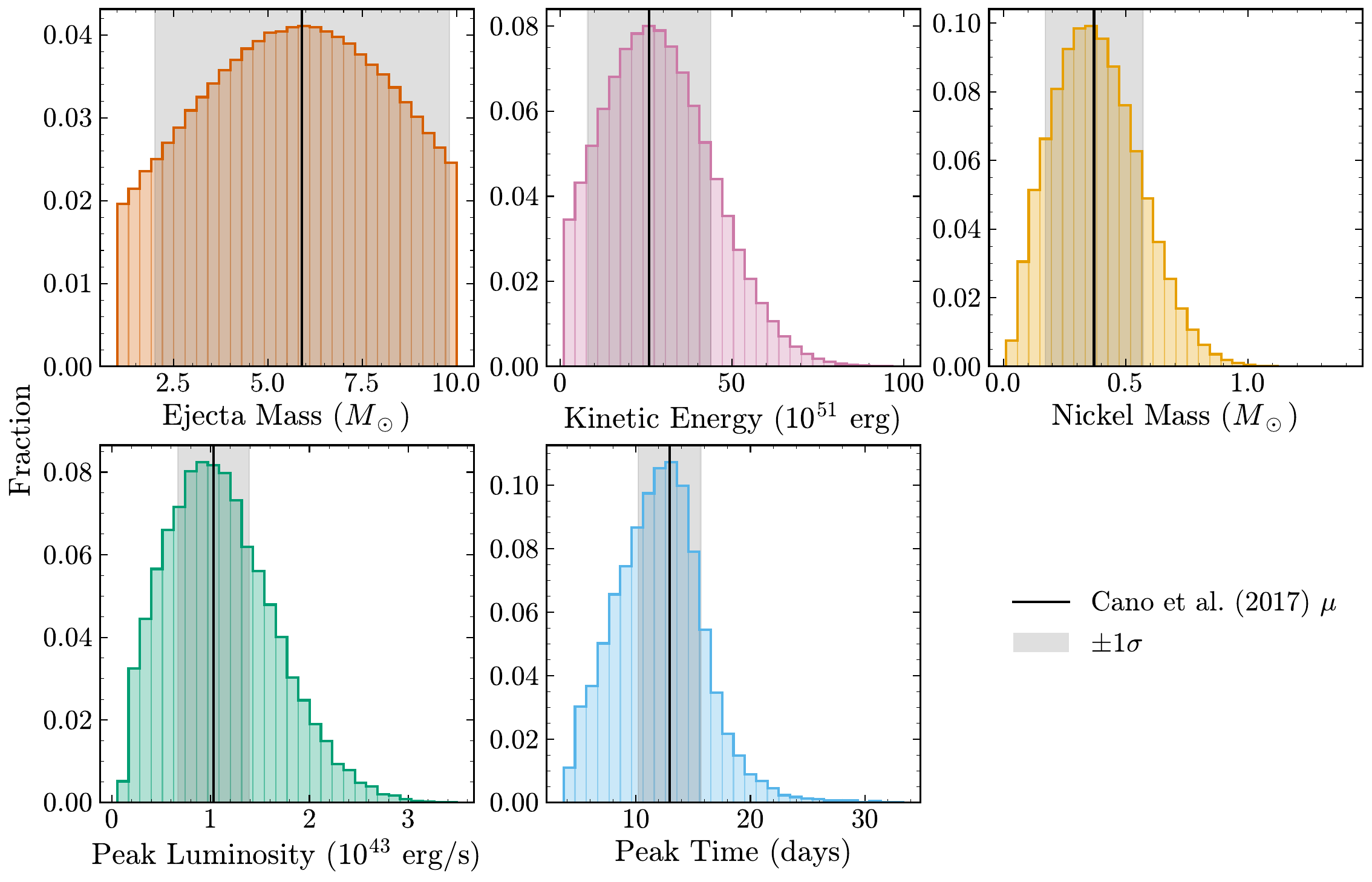}
    \caption{\textbf{Top row:} Injected distributions of ejecta mass ($M_{\rm ej}$), kinetic energy ($E_K$), and nickel mass ($M_{\rm Ni}$) for the simulated SN Ic-BL population. Each histogram shows the fraction of injected events per bin; the black line and shaded band mark the \cite{cano_observers_2017} sample mean and $\pm1\sigma$ for all GRB-related SNe, from which the priors (truncated Gaussians) are drawn. 
    \textbf{Bottom row:} Distributions of peak luminosity ($L_\text{peak}$) and time of peak ($t_\text{peak}$) calculated for the simulated SN Ic-BL population. These quantities are not input model parameters, but rather measured from the resultant population.}
    \label{fig:ibc_injected}
\end{figure*}

\subsection{Modeling Ic-BL Supernova Emission}\label{subsec:snmodel}

SNe Ic-BL that accompany lGRB events are typically more luminous than non-GRB associated Ic-BLs \citep{taddia_analysis_2019}. In order to generate a synthetic SN population representative of these distinct GRB-SNe, we reconstruct the observed population presented in \citep{cano_observers_2017}, which applies the same Arnett formalism for photospheric diffusion used in this work for both thermal models. 

Rather than the mixture of r-process elements that power KNe, our SN models are powered by the radioactive decay of nickel and cobalt. The heating rate for this central power source is given as \citep{chatzopoulos_generalized_2012}: 

\begin{equation}
L_{\mathrm{in}} = M_{\mathrm{Ni}}
\left[
(\varepsilon_{\mathrm{Ni}} - \varepsilon_{\mathrm{Co}})
\, e^{-t_{\mathrm{day}} / \tau_{\mathrm{Ni}}}
+ \varepsilon_{\mathrm{Co}}
\, e^{-t_{\mathrm{day}} / \tau_{\mathrm{Co}}}
\right].
\end{equation}

Here $\varepsilon_{\mathrm{Ni}} = 3.9 \times 10^{10}\,\mathrm{erg\,s^{-1}\,g^{-1}}$ and $\varepsilon_{\mathrm{Co}} = 6.8 \times 10^{9}\,\mathrm{erg\,s^{-1}\,g^{-1}}$ are the specific energy generation rates from $^{56}\mathrm{Ni}$ and $^{56}\mathrm{Co}$, respectively. $\tau_{\mathrm{Ni}} = 8.8\,\mathrm{days}$ and $\tau_{\mathrm{Co}} = 111.3\,\mathrm{days}$ are their e-folding lifetimes, $M_{\mathrm{Ni}}$ is the nickel mass, and $t_{\mathrm{day}}$ is the time in days \citep{nadyozhin_properties_1994}.

The input luminosity is identically diffused through the SN ejecta via Equation \ref{Eq:diffusion}. The ejecta opacity is fixed at $\kappa = 0.07 \text{ cm}^2 \text{ g}^{-1}$ (as in \citet{cano_observers_2017, cano_new_2013}). We obtain our distributions for ejecta velocity, ejecta mass, and nickel fraction $f_{\mathrm{Ni}}$ in which $M_{\mathrm{Ni}} = f_{\mathrm{Ni}} \times M_{\mathrm{ej}}$ from the population of observed GRB-SNe presented in \cite{cano_observers_2017}. The parameter space distributions of our simulated population are plotted and compared to the literature values in Figure \ref{fig:ibc_injected}.

\subsection{Modeling Afterglow Emission}\label{subsec:afterglow}

We use the modeling software \texttt{afterglowpy} \citep{Ryan2020} to simulate synchrotron emission in both short and long GRB afterglows. To reflect the traditional bimodal population scheme along with the recent long-merger observations, we construct three populations: sGRBs, lGRBs associated with collapsars, and lGRBs associated with compact mergers. Parameter distributions for each modeled population are discussed below.

\begin{figure}[]
    \centering
    \includegraphics[width=0.9\columnwidth]{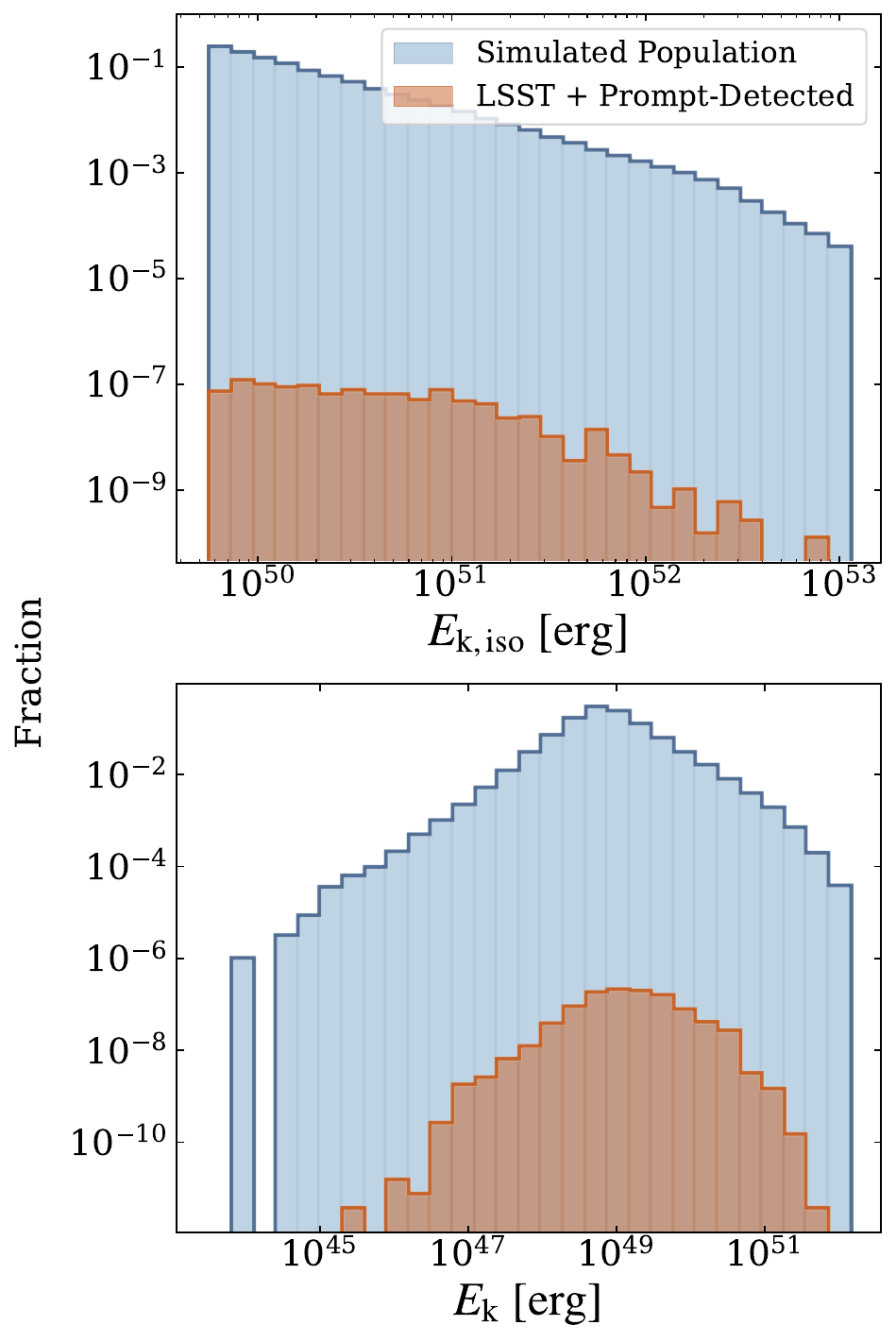}

\caption{Comparison of simulated sGRB afterglow energy distributions. The top panel shows isotropic-equivalent kinetic energy and the bottom panel shows collimation-corrected kinetic energy. The orange histogram represents the subset of LSST-detected events with detectable prompt emission weighted by the redshift-dependent event rate. Both histograms are normalized by the total number of simulations.} 
\label{fig:sgrb_graphs}
\end{figure}

\subsubsection{sGRBs}
Our sGRB afterglow sampling is guided by the distributions in \cite{Fong2015} summarized in \autoref{tab:sgrb_parameters}. The electron distribution power-law index, $p$, is sampled uniformly with a lower bound of $p=2.01$ imposed to satisfy the \texttt{afterglowpy} requirement that $p>2$. Jet half-opening angles, $\theta_{\rm core}$, are drawn from a normal distribution with a mean and standard deviation of $16^\circ \pm 10^\circ$ weighted by $\sin(\theta_{\rm core})/2$. The distribution is subsequently truncated at $30^\circ$ as values beyond this limit are not physically jets. While more recent analyses with larger samples exist \citep[e.g.][]{rouco2023jet}, the wider inferred distribution in \citet{Fong2015} appears necessary to keep our collimation-corrected rates (see \S \ref{sec:calibration}) consistent with recent NS merger rate upper limits inferred from GW observations \citep{2026arXiv260527226T}. We attribute the difference to \citet{Fong2015} including lower limits on opening angle in the population-level constraint.

Measurements of isotropic-equivalent kinetic energy, $E_{k,\rm iso}$, in sGRBs are relatively rare and biased toward higher values that produce afterglows bright enough to characterize. We therefore infer $E_{k,\rm iso}$ from scalings of the prompt gamma-ray energetics, which have larger samples and relevant literature. To generate a distribution for $E_{k,\rm iso}$, we first sample the peak gamma-ray isotropic luminosity, $L_{\mathrm{p,iso}}$, from a broken power-law luminosity function \citep{Wanderman2015}. 
\begin{equation}
    \phi(L) = \frac{dN}{d\mathrm{log}L} \propto
    \begin{cases}
    \left(\frac{L}{L_b}\right)^{-\alpha} & L < L_b \\
    \left(\frac{L}{L_b}\right)^{-\beta} & L \geq L_b
    \end{cases}
    \label{eq: lum_func}
\end{equation}
Sampling is performed in $\log_{10} L$ space using a rejection method, with values first drawn from a uniform distribution over the range $\log_{10} L \in [49.7, 53]$ and then accepted with a probability proportional to the normalized luminosity function \citep{Lamb2018}. From the combined Konus-Wind and Fermi-GBM sample of 33 sGRBs with measured redshift, we determine the median ratio of $L_{\mathrm{p,iso}}$ to total gamma-ray isotropic-equivalent prompt energies, $E_{\rm iso}$, to be $L_{\mathrm{p,iso}}/E_{\rm iso}=7.9$~s$^{-1}$ \citep{tsvetkova_konus-wind_2017, abbott_gravitational_2017}. This ratio is subsequently used to obtain an $E_{\rm iso}$ distribution from the sampled $L_{\mathrm{p,iso}}$ values.

 We then calculate the corresponding kinetic energies according to
\begin{equation}
    E_{k,\rm iso} = E_{\rm iso}\left(\frac{1}{\eta} - 1\right)
    \label{eq: Ekiso}
\end{equation}
assuming an efficiency of $\eta = 0.1$ \citep{beniamini_energies_2015}. As a consistency check, we compute the collimation-corrected kinetic energies, $E_{\rm k}$, from the sampled $\theta_{\rm core}$ and $E_{\rm k,iso}$ (\autoref{fig:sgrb_graphs}). 
\begin{equation}
    E_{\rm k} = E_{\rm k,iso} \, (1 - \cos \theta_{\rm{core}})
     \label{eq: Ektrue}
\end{equation}
We find a median value of $0.7^{+1.4}_{-0.4}\times10^{49}$ erg, consistent with the median value given in \cite{RoucoEscorial2023}.

\begin{figure}
    \centering
    \includegraphics[width=0.9\columnwidth]{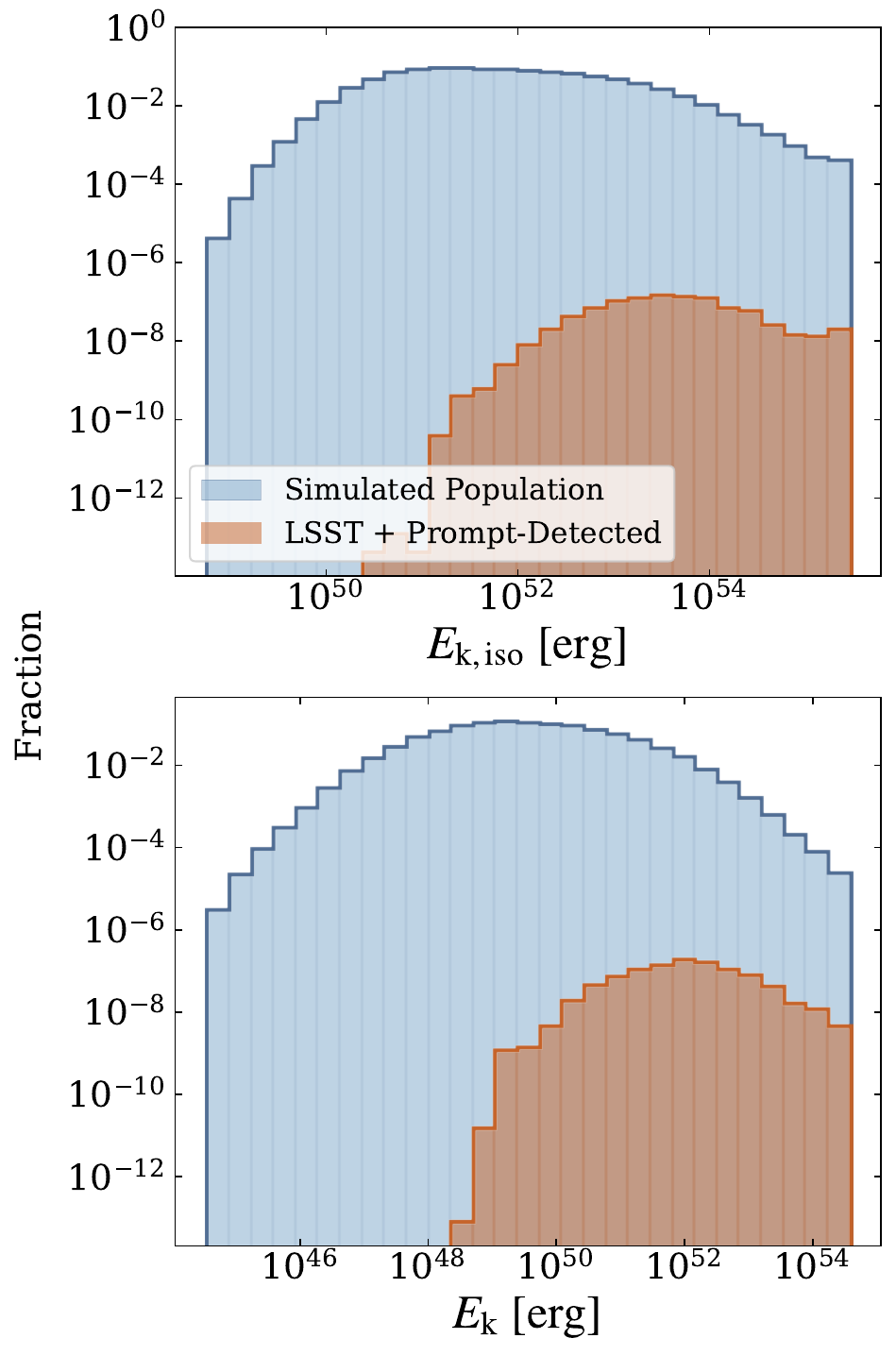}

    \caption{As \autoref{fig:sgrb_graphs}, but for the lGRB population.} 
    \label{fig:lgrb_graphs}
\end{figure}

\subsubsection{lGRB-Collapsars}
For collapsar-driven lGRB afterglows, we follow the same sampling procedure as described above, with parameters summarized in \autoref{tab:lgrb_params}. The circumburst density, $n_0$, is sampled separately for interstellar medium (ISM) and wind-like environments following \cite{Aksulu2022}, with each profile comprising 50\% of the total sample. $\theta_{\rm core}$ samples are drawn from a log-normal distribution reported by \cite{Goldstein2016lgrb}, with $\mu=0.77$ and $\sigma=0.37$ in $\log_{10}$ space, corresponding to a median of $5.9^\circ$ and a $1\sigma$ interval of $2.5^\circ-13.8^\circ$. The distribution is subsequently truncated at $30^\circ$. Values beyond this limit are not physically jets and are an artifact of prescribing a log-normal functional form to the opening angle distribution.

We sample $L_{\mathrm{p,iso}}$ according to Eq. \ref{eq: lum_func}, with parameters adopted from \cite{Liu2025}. The median ratio, $L_{\mathrm{p,iso}} / E_{\rm iso} = 0.25$~s$^{-1}$, is determined from the combined Konus-Wind and Fermi-GBM samples of lGRBs with measured redshift. We use this ratio to calculate $E_{\rm iso}$ and then convert to $E_{k,\rm iso}$ according to Eq. \ref{eq: Ekiso}. As a consistency check, we compute a distribution for $E_{\rm k}$ from $\theta_{\rm core}$ and $E_{\rm k,iso}$. We find that $90\%$ of the $E_{\rm k}$ distribution lies within the range of $10^{48}-4\times10^{53}$ $\mathrm{erg}$ reported by \citet[][Figure 8]{OConnor2023}, with $9.98\%$ of the sample extending to lower energies and $0.02\%$ to higher energies. \autoref{fig:lgrb_graphs} shows the sampled energy distributions overlaid with the subset of LSST-detected events with detectable prompt emission. The distributions are normalized by the total number of samples, with the detected subset additionally weighted by the redshift-dependent event rate. We note that the detected distribution lies at higher energies, consistent with observational selection bias.

\subsubsection{lGRB-Mergers}
There are only a few known lGRBs consistent with a merger origin \citep{levan_gamma-ray_2026}. They are distinguished from sGRBs from mergers by longer durations and higher total gamma-ray isotropic-equivalent prompt energies. They are otherwise consistent across peak luminosity, local density, star formation rate, and afterglow-to-prompt brightness. However, assuming these bursts do have a merger origin, they have a total energy reservoir comparable to neutron star mergers and will arise in lower density environments from their natal kicks and significant delay times (which allow them to migrate further from galactic star-forming regions). As such, our lGRB merger population draws from the sGRB parameter distributions.

\begin{deluxetable*}{l l l l}[tb]
\tablecaption{sGRB Afterglow Sampled Parameters \label{tab:sgrb_parameters}}
\tablewidth{0pt}
\tabletypesize{\footnotesize}

\tablehead{
\colhead{Parameter} & \colhead{Values} & \colhead{Units} & \colhead{Sampling Distribution}
}
\startdata
\(p\) & 2.01 -- 3.19 & --- & Uniform \\
\(\epsilon_e\) & 0.1 & --- & --- \\
\(\epsilon_B\) & 0.01, 0.1 & --- & --- \\
\(\theta_{\rm core}\) & \(\mu=16\), \(\sigma=10\) & deg & Normal, weighted by solid angle \\
\(\theta_{\rm view}\) & 0 -- 90 & deg & Uniformly sampled in \(\cos\theta\) \\
\(L_{\rm p, iso}\) & \(5\times10^{49}\) -- \(9.8\times10^{52}\) & erg$\cdot {\rm s}^{-1}$& Broken power-law luminosity function \\
\(E_{\rm k, iso}\) & \(5.6 \times 10^{49}\) -- \(1.1 \times 10^{53}\) & erg & See text \\
\(E_{\rm k}\) & \(3.2 \times 10^{43}\) -- \(1.4 \times 10^{52}\) & erg & See text \\
\(n\) & \(5.3 \times 10^{-6}\) -- 60.0 & cm\(^{-3}\) & Sampled directly from \cite{Fong2015} \\
\enddata
\tablecomments{Here, $p$ is the electron power-law index, $\epsilon_e$ and $\epsilon_B$ are the electron and magnetic field energy fractions, respectively, $\theta_{\rm core}$ is the jet half-opening angle, $\theta_{\rm view}$ is the observer viewing angle, $L_{\rm p,iso}$ is the isotropic-equivalent peak luminosity, $E_{\rm k,iso}$ is the isotropic-equivalent kinetic energy, $E_{\rm k}$ is the beaming-corrected kinetic energy, and $n$ is the circumburst density.
}
\end{deluxetable*}

\begin{deluxetable*}{l l l l}[tb]
\tablecaption{lGRB Afterglow Sampled Parameters\label{tab:lgrb_params}}
\tablewidth{0pt}
\tablehead{
\colhead{Parameter} & \colhead{Values} & \colhead{Units} & \colhead{Sampling Distribution}
}
\startdata
\(p\) & 2.01 -- 3 & --- & Uniform \\
\(\epsilon_e\) & 0.01 -- 0.15 & --- & Log-uniform \\
\(\epsilon_B\) & \(10^{-6}\) -- \(10^{-2}\) & --- & Log-uniform \\
\(\theta_{\rm core}\) & \(\mu=0.77\), \(\sigma=0.37\) & --- & Log-normal \\
\(\theta_{\rm view}\) & 0 -- 90 & deg & Uniformly sampled in \(\cos\theta\) \\
\(L_{\rm p, iso}\) & \(10^{49}\) -- \(7.8\times10^{53}\) & erg$\cdot {\rm s}^{-1}$& Broken power-law luminosity function \\
\(E_{\rm k, iso}\) & \(5.7 \times10^{48}\) -- \(2.9 \times 10^{55}\) & erg & See text \\
\(E_{\rm k}\) & \(3.5\times10^{44}\) -- \(3.7\times10^{54}\) & erg & See text \\
\(n_{\rm ISM}\) & 0.003 -- 389 & cm\(^{-3}\) & Log-uniform \\
\(n_{\rm wind}\) & 1.5 -- 151 & cm\(^{-3}\) & Log-uniform \\
\enddata
\tablecomments{Definitions follow \autoref{tab:sgrb_parameters}. Here, $n_{\rm ISM}$ denotes the circumburst density for an ISM-like environment, and $n_{\rm wind}$ for a wind-like environment with a reference radius of \(10^{17} \rm cm\).}
\end{deluxetable*}

\subsection{LSST Simulation}\label{subsec:sim}

\begin{figure*}[tb]
    \centering
    \includegraphics[width=\linewidth]{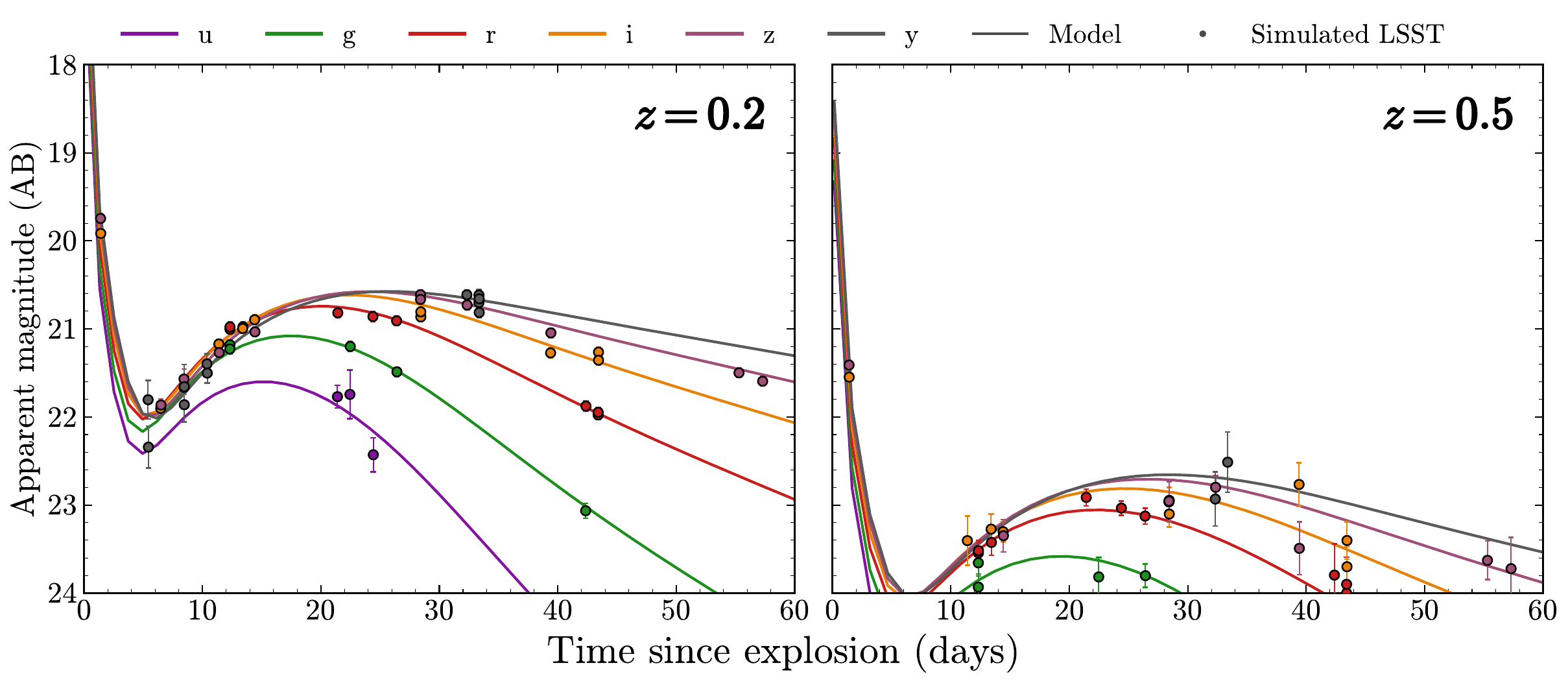}
    \caption{Representative light curves of a joint SN Ic-BL $+$ lGRB
    afterglow model, shown for the same event at $z=0.2$ (left) and
    $z=0.5$ (right). Solid curves are the model apparent magnitude in each LSST band; points with error bars are the corresponding synthetic observations, obtained by sampling the model at the \texttt{OpSim} visit cadence and applying the survey photometric noise (epochs with $\mathrm{S/N}>3$ are shown). The optical peak is dominated by the SN, with the afterglow contributing only at $\lesssim$ a few days post-explosion; at $z=0.5$ the SN remains detectable across several bands, though with fewer epochs and lower S/N than at $z=0.2$.}
    \label{fig:lc}
\end{figure*}

We generate synthetic LSST light curves of our model populations using the observing cadence and conditions from the LSST Operations Simulator, \texttt{OpSim} \citep[][]{delgado_lsst_2014}. \texttt{OpSim} reproduces the mechanical conditions and constraints of the LSST telescope system, along with its planned observing strategy and survey footprint. It also models the weather and environmental factors that determine the depth and sampling of each visit, yielding realistic time sampling and photometric uncertainties for observations. To build each light curve, we inject a model at a random sky position, explosion epoch, and redshift, and we sample the event at the corresponding \texttt{OpSim} visits with their associated noise. Figure \ref{fig:lc} depicts an example simulated light curve from our sample. Our simulation uses \texttt{OpSim} v5.3 cadences.

For each event class, we produce a set of simulations by injecting $\simeq$200{,}000 models at each redshift bin. This large injection size minimizes small-number sampling noise, especially at redshifts where detection efficiency is low. Each injection samples a model from the parameter distributions described in Section \ref{sec:models}. From these injections we calculate detection efficiencies per redshift, which are then converted to expected all-sky detection rates by integrating against the theoretical volumetric event rate over redshift.

\section{Volumetric Rate Modeling}\label{sec:rates}

\subsection{Rate Evolution}\label{subsec:rate_evolution}

For the lGRB-collapsar simulation, we adopt the redshift-dependent rate of \cite{fryer_properties_2022}, who compute the cosmic lGRB rate by folding the star formation history together with a metallicity- and IMF-dependent collapsar efficiency (the fraction of star-forming mass that produces a core with enough angular momentum to launch a jet) calibrated to the lGRB rate observed by Swift-BAT \citep{krimm_swiftbat_2013}. Their rate tracks the star formation rate while increasing toward high redshift by the rising GRB efficiency at low metallicity. We take this as the shape of our collapsar-channel rate density $\mathcal{R}(z)$, normalized to a local ($z=0$) volumetric rate (which we compute in Section \ref{sec:calibration} by calibrating our GRB rates to GBM detection rates). 

To compute rate evolution for the merger channels, we instead adopt the BNS merger rate of \cite{boesky_binary_2024}, who compute the cosmic compact-binary merger rate density from binary population synthesis, convolving the cosmic star formation history with the distribution of merger delay times over a grid of models that vary common-envelope efficiency, stable mass-transfer efficiency, and SN natal kick strengths. Because the delay times shift mergers to later cosmic times, their rate peaks at lower redshift than the star formation rate itself. We take this BNS rate as the shape of our merger-channel rate density $\mathcal{R}(z)$, shared by both the sGRB-KN and the merger-origin lGRB populations. As for the collapsar channel, we normalize this shape to a local ($z=0$) volumetric rate (below).

\subsection{Local Rate Calibration}\label{sec:calibration}

For each simulated population, we calculate an annual Fermi-GBM prompt emission detection rate and calibrate it to the observed Fermi-GBM rate. Prompt emission is considered detectable in our simulations for on-axis events with a calculated peak flux (Eq. \ref{eq:peak_flux}) above detection thresholds of $2.18\ \mathrm{ph\ cm^{-2}\ s^{-1}}$ for sGRBs on a 64-ms peak flux timescale and $0.65\ \mathrm{ph\ cm^{-2}\ s^{-1}}$ for both lGRB populations on a 1024-ms peak flux timescale, determined from the Fermi-GBM peak flux detection efficiency curves. Comparing these to the Fermi-GBM detection rate allows us to scale the local rate of the joint-component simulations with detected prompt emission, calibrating our overall rates to the observed population of GRBs. To do this, we first sample $z$ for each population using inverse cumulative distribution function (CDF) sampling, with the CDF constructed from the differential intrinsic on-axis event rate 
\begin{equation}
    \frac{dN}{dz} =  f_{c}\ \rho_0\ \mathcal{R}(z) \frac{dV_c}{dz}\,
    \label{eq:dN_dz}
\end{equation}
integrated from $z=0.01$ to $z=10$. Here, $\frac{dV_c}{dz}$ is the differential comoving volume per redshift interval in units $\mathrm{Gpc}^3$, $f_{c}$ is the empirical on-axis fraction determined from the simulated populations, $\rho_0$ is the local volumetric rate density initially assumed to be $100\ \mathrm{Gpc}^{-3}\ \mathrm{yr}^{-1}$, and $\mathcal{R}(z)$ is the normalized rate evolution adopted for each respective population. For each simulated event, we calculate $d_L(z)$ and a cosmological $k$-correction \citep{Bloom2001}:
\begin{equation}
    k = \frac{\int_{1/(1 + z)}^{10^4/(1+z)}E\times N(E)dE}{\int_{E_1}^{E_2}E\times N(E)dE} 
    \label{eq:k_correction},
\end{equation}
 where $E_1=50\ \mathrm{keV}$ and $E_2 = 300\ \mathrm{keV}$, the nominal Fermi-GBM energy range, and $N(E)$ is the assumed spectral shape. Informed by \cite{Poolakkil2021}, we adopt the classical empirical spectral functions for short and long GRBs with associated median values. For lGRBs we utilize the Band function \citep{Band1993}, being a specific form of a smoothly broken power-law, with low-energy index $-0.64$, high-energy index $-2.69$, and peak energy $457\ \mathrm{keV}$. For short GRBs we use a Comptonized model, being a power-law with an exponential cutoff, with low-energy index $-0.39$ and peak energy $798\ \mathrm{keV}$. The $L_{\mathrm{p,iso}}$ sample is then converted to an equivalent observer peak photon flux sample according to Eq. \ref{eq:peak_flux}, where the $k$-correction converts the rest-frame bolometric $L_{\mathrm{p,iso}}$ to an observer-frame peak energy flux, and the mean photon energy, $\langle E \rangle$, calculated from $N(E)$ over 50--300$\ \mathrm{keV}$, converts the energy flux to a photon flux.
\begin{equation}
    P = \frac{L_{\mathrm{p,iso}}}{4\pi \cdot d_L^2 \cdot k}\ \frac{1}{\langle E \rangle}
    \label{eq:peak_flux}
\end{equation}
We impose completeness thresholds of $4\ \mathrm{ph\ cm^{-2}\ s^{-1}}$ for sGRBs on a 64-ms peak flux timescale and $1\ \mathrm{ph\ cm^{-2}\ s^{-1}}$ for both lGRB samples on a 1024-ms peak flux timescale. These thresholds were determined by identifying the peak fluxes above which the Fermi-GBM detection efficiency is equal to 1. We scale the number of detections by the Fermi-GBM all-sky observing fraction of $0.59$, accounting for instrument down-time and Earth occultation \citep{Burns2019}. Additionally, we multiply detections by an all-sky normalization factor calculated as the intrinsic event rate divided by the total number of simulations. The resulting normalized detection rates are used to calculate a collimation-corrected $\rho_0$ for each population. We first determine the annual GBM rate above the adopted completeness thresholds for the short and long populations. For the lGRB population, we separate this rate with a fiducial estimate of 7.5\% for mergers and 92.5\% for collapsars. The input $\rho_0$ for each population is then scaled by the corresponding Fermi-GBM complete event rate divided by the simulated event rate, providing a collimation-corrected $\rho_0$. These values, along with the on-axis $\rho_0$, are reported in Table~\ref{tab:rates_f50_gbm}.

The separation of lGRBs into mergers and collapsars requires an additional assumption on their relative contributions. We assume each channel contributes 50\% ($f = 0.50$) to detected lGRBs within a redshift of 0.3, consistent with the middle range given in \citep{levan_gamma-ray_2026}.

The on-axis collapsar and short merger rates are comparable with existing literature, when compared at the same minimum luminosities~\citep{salvaterra_2012, Wanderman2015}. The collimation-corrected rates for sGRBs are near the median binary neutron star merger rates inferred from GW observations \citep{collaboration_gwtc-50_2026}. We note that the assumed jet opening-angle distributions have a strong effect on our collimation-corrected $\rho_0$ values.

\begin{table}
\centering
\caption{Volumetric rates at \(f=0.50\), GBM depth (\(P>1\), \(z<0.3\)).
Collimation-corrected \(\rho_0\) and on-axis rates are in
Gpc$^{-3}$\,yr$^{-1}$.} 
\label{tab:rates_f50_gbm}
\begin{tabular}{lccc}
\hline
Channel & \(\rho_0\) & on-axis & $L_{\mathrm{min}}$ $[10^{49}\ \mathrm{erg/s}]$ \\
\hline
Collapsars    & 16.9 & 0.21 & 1 \\ 
Long mergers  & 5.50  & 0.33 & 5 \\ 
Short mergers       & 63.6 & 3.83  & 5 \\ 
\hline
\end{tabular}
\end{table}

\begin{deluxetable*}{lcccccc}[tb]
\tablecaption{Key LSST detection rates (yr$^{-1}$) for combined transient models. \label{tab:rates_key}}
\tablewidth{0pt}
\tablehead{\colhead{Class} & \colhead{$\rho_0$} & \colhead{$N_{5}\!\ge\!2$} & \colhead{$N_{5}\!\ge\!5$} & \colhead{$N_{5}\!\ge\!10$} & \colhead{Fast fade} & \colhead{Multi-band}}
\startdata
\textbf{Ic-BL $+$ lGRB} & 16.9 & 406 & 205 & 92.8 & \nodata & 354 \\
\quad \textit{nonthermal} & \nodata & 23.6 & 9.3 & 4.2 & \nodata & 20.3 \\
\quad\quad \textit{off-axis} & \nodata & 11.8 & 4.7 & 2.3 & \nodata & 10.3 \\
\hline
\textbf{KN $+$ sGRB} & 63.6 & 2.9 & 0.47 & 0.11 & 0.19 & 2.4 \\
\quad \textit{nonthermal} & \nodata & 0.80 & 0.14 & 0.04 & 0.08 & 0.68 \\
\quad\quad \textit{off-axis} & \nodata & 0.23 & 0.04 & 0.02 & 0.02 & 0.20 \\
\hline
\textbf{Merger $+$ lGRB} & 5.5 & 0.27 & 0.04 & 0.010 & 0.02 & 0.21 \\
\quad \textit{nonthermal} & \nodata & 0.09 & 0.02 & 0.005 & 0.009 & 0.07 \\
\quad\quad \textit{off-axis} & \nodata & 0.03 & 0.005 & 0.001 & 0.002 & 0.02 \\
\enddata
\tablecomments{Per-year detection rates of the three combined transient models, each computed by simulating $N\simeq200{,}000$ injections at each redshift bin. The combined models are given in bold; indented \emph{nonthermal} rows give the afterglow-dominated subset and the further-indented \emph{off-axis} rows the subset viewed outside the jet core ($\theta_{\rm obs} > \theta_{\rm core}$). $\rho_0$ is the assumed local ($z=0$) volumetric rate in Gpc$^{-3}$\,yr$^{-1}$. Here, $N_5$ refers to number of epochs with S/N$>$5; a light curve is considered detected if at least 2 epochs are observed at S/N$>$5, i.e. $N_5\geq2$. \textit{Fast fade} flags a rest-frame post-peak decline steeper than $0.3$ mag\,day$^{-1}$ at $>2\sigma$ in at least one band (KNe only). \textit{Multi-band} requires S/N$>$5 epochs in more than one filter. See Appendix Table~\ref{tab:rates} for the individual component runs, all metrics, and full definitions.}
\end{deluxetable*}

\begin{deluxetable*}{lcccccccc}[tb]
\tablecaption{Key LSST detection rates (yr$^{-1}$) among events \emph{detectable by Fermi-GBM}. \label{tab:promptmetrics_key}}
\tablewidth{0pt}
\tablehead{\colhead{Class} & \colhead{$\rho_0$} & \colhead{$N_{5}\!\ge\!2$} & \colhead{$N_{5}\!\ge\!5$} & \colhead{$N_{5}\!\ge\!10$} & \colhead{Late ($>14$\,d)} & \colhead{Fast fade} & \colhead{Multi-band}}
\startdata
Ic-BL $+$ lGRB & 16.9 & 18.0 & 8.4 & 4.1 & 5.2 & \nodata & 16.0 \\
KN $+$ sGRB & 63.6 & 0.27 & 0.06 & 0.02 & \nodata & 0.03 & 0.23 \\
Merger $+$ lGRB & 5.5 & 0.06 & 0.01 & 0.004 & \nodata & 0.007 & 0.05 \\
\enddata
\tablecomments{As \autoref{tab:rates_key}, but for the subset of events with detectable prompt GRB emission. \textit{Late} metric flags any event with detections $>14$ rest-frame days after explosion. See Appendix Table~\ref{tab:promptmetrics} for all detection rates and metric definitions.}
\end{deluxetable*}

\begin{figure}
    \centering
    \includegraphics[width=\columnwidth]{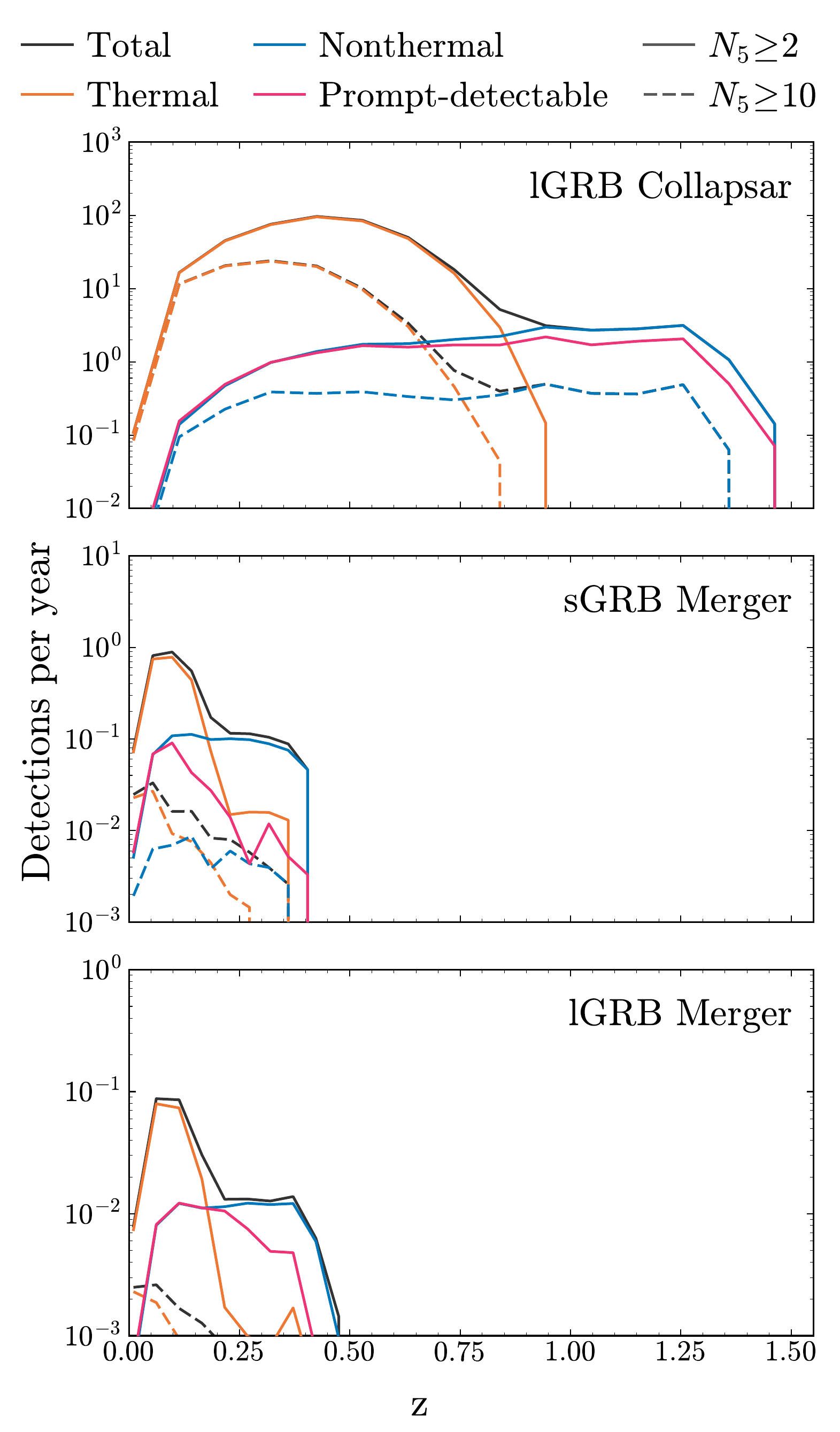}
    \caption{LSST detection rates (events per year) versus redshift $z$ for the three combined transient models, top to bottom: Ic-BL$+$lGRB (collapsar), KN$+$sGRB, and KN$+$lGRB (merger). In each panel, the black curve is the total rate, and the orange and blue curves give the subsets whose optical peak is dominated by the thermal (SN/KN) and nonthermal (afterglow) emission respectively; the pink curve is the prompt-detectable subset. Solid lines denote the $N_5\geq2$ detection metric ($\geq2$ epochs at S/N$>5$) and dashed lines the $N_5\geq10$ metric (the prompt-detectable curve is shown for $N_5\geq2$ only). Rates are weighted by the appropriate volumetric rate for each channel and its local normalization (\S\ref{sec:calibration}).}
    \label{fig:combinedrates}
\end{figure}

\section{Predicted Detection Rates}\label{sec:results}

In this section, we discuss the computed LSST detection rates, summarized in Table~\ref{tab:rates_key}. This includes rates of lGRB-collapsar systems, lGRB-merger systems, and sGRB-merger systems, calculated for several different detection threshold metrics. Additional metrics and their definitions are reported in Appendix Table \ref{tab:rates}. In these tables $N_5$ refers to the number of observations in a given light curve that have a signal-to-noise ratio of at least 5 ($S/N >5$). We define a detected event as one with $N_5 \geq 2$.

For the primary joint-component simulations, we compute the subset of events which will have detectable prompt emission based on their GRB properties (see Section \ref{sec:calibration} for how prompt-detectability is specified). These values correspond to the approximate lower limits of the Fermi-GBM detection efficiency curves. Rates of these subgroups are isolated in Table \ref{tab:promptmetrics_key}, with additional detection thresholds in Appendix Table \ref{tab:promptmetrics}. We plot computed detection rates as a function of redshift epoch for all three primary simulations in Figure \ref{fig:combinedrates}.

\subsection{Collapsars}\label{sec:collapsar}

Using the local ($z=0$) rate of 16.9  lGRB-collapsar events $\text{yr}^{-1}\text{ Gpc}^{-3}$ (\S \ref{sec:calibration}), we find an expected $\simeq400$ lGRB-collapsar events per year will be detectable by LSST either by their thermal SN component, non-thermal afterglow component, or both. This aggregates to an expected $\simeq 4{,}000$ detected events over the 10-year survey. Beyond the baseline threshold, we find the majority of detected light curves are well sampled; roughly half ($\simeq50\%$) are recovered in at least five S/N$>5$ epochs and about a quarter ($\simeq23\%$) in ten or more. A large majority ($\simeq87\%$) have multi-band photometry, providing some level of color information. Fewer events are observed early, however these still amount to $\simeq$23 light curves with early detections ($\geq2$ S/N$>5$ epochs within 3 rest-frame days of explosion). We also find $\simeq50$ events per year which peak brighter than $m_\text{AB}=22$ among those with $\ge10$ S/N$>5$ epochs. We isolate events that are detected within Rubin’s deep-drilling fields (DDFs) and find that the deeper, higher cadence fields contribute only $\simeq1\%$ of detections at the baseline threshold and $\simeq2\%$ even among the best-sampled ($\geq10$ S/N$>5$ epoch) events.

As afterglow detection is rare and highly dependent on observing angle, it is not surprising that the majority of these detections come from the SN emission; out of the combined-model simulations, $\simeq94\%$ of detected light curves have a peak detected flux that is dominated by thermal emission. This metric alone does not inform whether a light curve may still have a recoverable afterglow. However, of these SN-dominated light curves, we find only $\simeq.3\%$ (or $\simeq$ 1 per year) have non-peak detections with dominating afterglow emission. We will thus be unable to constrain the presence of an afterglow, or lack-thereof, in most LSST-detected Ic-BLs through photometry alone. 

The redshift-dependent rates of the ``thermal-dominated'' detections are plotted in Figure \ref{fig:combinedrates}, alongside the counterpart ``nonthermal-dominated'' and total rates. The evolution shows a more local thermal-dominated peak near $z\simeq0.4$, whereas afterglow contribution begins to drive detections near $z\simeq0.9$, with detections reaching a second, nonthermal dominated peak near redshift $z\simeq1.3$. The GRB afterglows ergo extend LSST's reach in detecting emission from collapsar systems by roughly a factor of two, with thermal detections dropping at $\simeq5$ Gpc ($z\simeq0.9$) while nonthermal detections peak at a luminosity distance of $\simeq9$ Gpc ($z\simeq1.3$) and extend to $\simeq11$ Gpc ($z\simeq1.5$).

\begin{figure*}
    \centering
    \includegraphics[width=\linewidth]{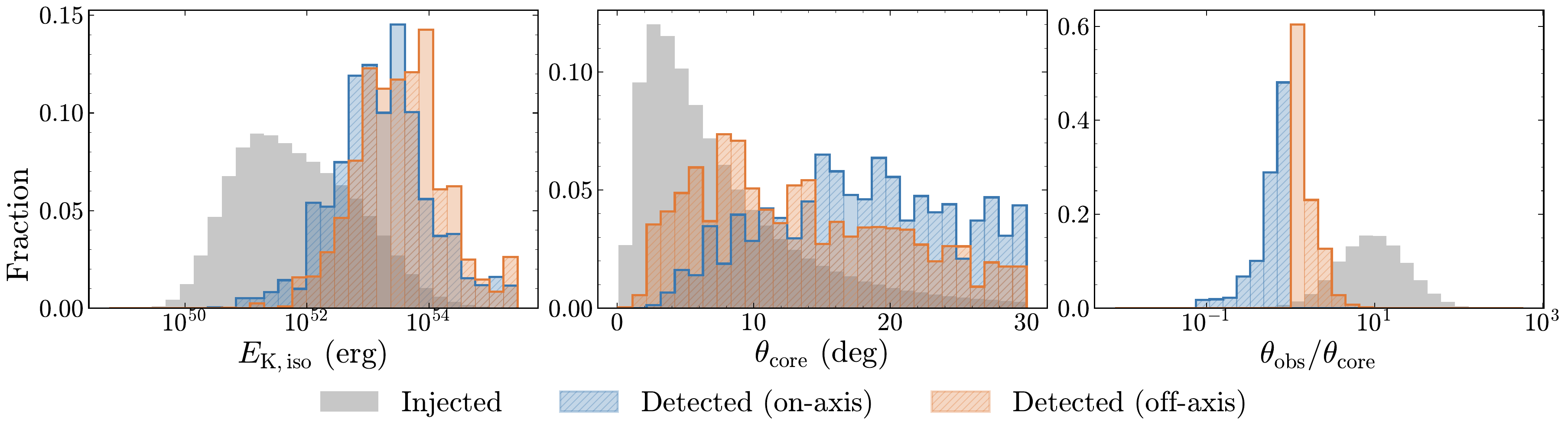}
    \caption{Retrieved distributions of the afterglow (GRB) parameters for the Ic-BL$+$lGRB model: isotropic-equivalent burst energy $E_0$ (left), jet core angle $\theta_{\rm core}$ (center), and viewing ratio $\theta_{\rm obs}/\theta_{\rm core}$ (right; the dashed edge at unity marks the on/off-axis boundary). Gray shows the full injected population and the colored histograms show the LSST-detected, nonthermal (afterglow)-dominated events, split into on-axis ($\theta_{\rm obs}\le\theta_{\rm core}$) and off-axis ($\theta_{\rm obs}>\theta_{\rm core}$) subsets. Histograms are normalized to unit area, so the panels compare shapes of the distributions rather than absolute rates, as the detected populations represent a small fraction of those injected. The detected afterglows peak at $E_0 \simeq 3\times10^{53}$\,erg (on-axis) and $\simeq 1\times10^{54}$\,erg (off-axis), with core angles peaking near $\theta_{\rm core}\simeq 15^\circ$ on-axis and $\simeq 8^\circ$ off-axis.}
    \label{fig:lgrboverlay}
\end{figure*}

We separate nonthermal/afterglow-detected events into on- and off-axis subgroups (see Table \ref{tab:rates_key}), in which we approximate an on-axis GRB as being observed at a viewing angle within the angle of the jet itself ($\theta_\text{obs} \leq \theta_\text{core}$). We neglect consideration of jet visibility beyond the opening angle as top-hat jets are already an approximation, and we expect the change to be small compared to our overall error budget. Notably, this allows us to isolate off-axis events detectable as orphan afterglows, for which the optical afterglow may be observed despite the absence of a prompt GRB detection. We find that, out of $\simeq24$ yearly afterglow-bright light curves, $\simeq12$ of these will be off-axis, for a total of $\simeq120$ over the course of the survey. Within these, $\simeq2.3$ yearly events will be well sampled ($N_5\geq10)$, yielding $\simeq23$ total orphan afterglows which can more plausibly be classified as such.

We compare the jet properties (isotropic-equivalent burst energy $E_0$ and core angle $\theta_{\rm core}$) of these afterglow-detected events to the full injected distribution in Figure~\ref{fig:lgrboverlay}, again separating the detected afterglows into on- and off-axis populations. As expected, more energetic jets are preferentially detected, shifting the observable population to higher energies by $\simeq1.6$ orders of magnitude in the median and the distribution peak by $\simeq2.3$ orders of magnitude. Off-axis afterglow detections require larger intrinsic energies to counteract the de-beamed jet emission viewed outside of the core. Accordingly, we retrieve an orphan afterglow population peaking $\simeq3\times$ higher in energy than the on-axis distribution.

Detections also bias towards wider jets (Figure \ref{fig:lgrboverlay}, middle panel), for which a larger range of viewing angles fall within or near the beam. Off-axis detections, however, counterintuitively prefer smaller $\theta_{\rm core}$ values overall than on-axis detected events, peaking near $\simeq8^\circ$ versus the on-axis peak near $\simeq15^\circ$. The viewing-ratio distribution $\theta_{\rm obs}/\theta_{\rm core}$ (right panel) reveals that the vast majority ($\simeq82\%$) of these events are viewed only marginally off axis ($\theta_{\rm obs}/\theta_{\rm core}\lesssim2$). In such events, the narrower concentration of burst energy and subsequent higher isotropic equivalent luminosity increases detectability, while observations are still near enough to the jet core to receive detectable emission. This selection effect appears to supersede the opposing geometric bias towards wider jets in general. Because simulation provides a direct mapping from intrinsic population to a recoverable one, our findings here can inform future efforts to de-bias empirical observations and enable more accurate modeling of jet populations.

Finally, out of all LSST-detectable events, we compute the subset in which prompt GRB detection is also possible via high-energy monitors such as Fermi-GBM, considering only on-axis events (see \S\ref{sec:calibration}). We isolate these prompt-detectable events and report their detection rates across all previously defined metrics in \autoref{tab:promptmetrics_key}, with the complete set of metric rates given in Appendix \autoref{tab:promptmetrics}. Of the LSST-detectable collapsar (Ic-BL $+$ lGRB) population, $\simeq18$ events per year should coincide with a detectable prompt gamma-ray signal, or $\simeq180$ over the survey lifetime. Because the bright, on-axis afterglows of these bursts typically dominate the optical peak, most events are afterglow-dominated. To isolate light curves that would be flagged as containing SN emission, we screen light curves with detections at more than 14 rest-frame days after explosion (this number is qualitatively similar to requiring SN-dominated detections at $>14$ days). We find this results in $\simeq5$ flagged GRB-SN per year, or $\simeq50$ across the survey, approximately doubling the existing catalog \citep{cano_observers_2017}.

\subsection{lGRB + Mergers}\label{sec:longmerger}

The merger-driven lGRB channel is considerably rarer than the collapsars. Adopting a local rate of 5.5 subpopulation events $\text{yr}^{-1}\text{ Gpc}^{-3}$ (\S \ref{sec:calibration}), we find only $\simeq0.3$ per year are detectable, or $\simeq3$ across the decade-long survey, with detectability confined to $z\simeq0.5$. Because these events are overall dimmer and faster-evolving than the collapsars, we find they are poorly sampled in the survey ($\simeq15\%$ with $N_5\geq5$ and $\simeq4\%$ with $N_5\geq10$) and a larger share of these well-sampled detections comes from the higher-cadence observing fields. While $\simeq3\%$ of all detected events are found in deep-drilling fields, this number rises to $\simeq16\%$ of the well-sampled $N_5\geq10$ events. Detections are largely multi-band ($\simeq78\%$) and recovered early ($\ge2$ epochs at S/N$>$5 within 3 rest-frame days of explosion; $\simeq85\%$). For the merger events we additionally screen for more rapid decay, as is characteristic of KNe. We flag a post-peak fading rate exceeding $0.3$ mag\,day$^{-1}$ (rest frame) at $>2\sigma$ significance, measured from a linear fit to the S/N$>5$ photometry in at least one band, which approximately $7\%$ of merger detections satisfy.

Detections are majority thermal, though with a substantial afterglow contribution: $\simeq67\%$ are KN-dominated and $\simeq33\%$ afterglow-dominated. The KN dominates very locally (\autoref{fig:combinedrates}), peaking near $z\simeq0.06$, while beyond $z\simeq0.2$ essentially all detections are afterglow-driven, reaching a second, nonthermal peak near $z\simeq0.3$. For these systems, the lGRB afterglow roughly triples the distance over which they can be observed, though only a handful of events are recovered at that range. However, with so few confident long-merger detections, population demographics here are highly speculative.

\subsubsection{Collapsar/Merger Discrimination}

As for many transients, LSST will assemble for the first time a uniform sampling of nearby lGRB events in the optical. Here, we explore LSST's ability to identify the progenitor of a lGRB, and specifically what can be inferred when its accompanying thermal transient goes undetected.

To quantify how confidently a non-detection rules out an accompanying SN, we compute the probability $P(d)$ that a SN, had it occurred at luminosity distance $d$, would have been serendipitously recovered under LSST's standard observing mode, averaging our peak-flux detection efficiency over the intrinsic Ic-BL peak-luminosity function. Conditioning on the burst lying within LSST's footprint, $P(d)$ isolates the survey's photometric completeness. We find this probability plateaus at $\simeq0.93$ even locally, as the survey's default cadence occasionally fails to sample a SN near peak regardless of its brightness. Adopting the faintest 10$\%$ of the luminosity function as a conservative bound, we find that a non-detection excludes an accompanying SN at $90\%$ confidence out to $z\simeq0.05$. Within this distance even a sub-luminous Ic-BL would have been detectable, such that its absence reflects a genuine non-detection rather than insufficient depth. 
It is very unlikely LSST will detect any lGRB this local by chance. In fact, our aggregate lGRB simulations recover virtually zero afterglow-dominated events below the calculated redshift $z\simeq0.05$, and only $\simeq 1$ SN-detected collapsar event over the entire 10 year survey. We thus conclude that progenitor-discrimination of lGRBs will not be possible via serendipitous LSST detection. A Target of Opportunity (ToO) strategy that triggers deep, high-cadence observation of select well-localized lGRBs would be needed to search for or confidently discount accompanying SN presence.

We note that this calculation neglects cases in which SN emission is hidden behind coincident afterglow emission, however we expect this effect to be small, as the supernova peak typically occurs weeks after the days-long afterglow fade. In our simulations, only $\simeq6\%$ of collapsar detections are afterglow-dominated at peak, however essentially all ($>99.99\%$) of these events occur beyond our discrimination distance of $\simeq0.2$ Gpc, in which an undetected supernova is uninformative regardless.

\begin{figure*}
    \centering
    \includegraphics[width=\linewidth]{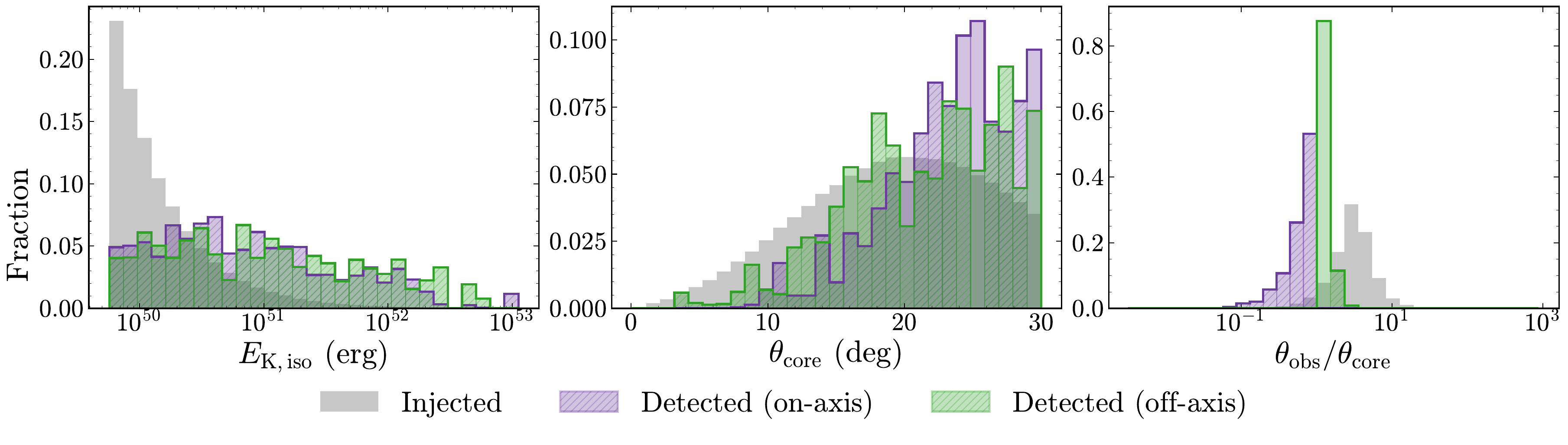}
    \caption{As in Figure~\ref{fig:lgrboverlay}, but for the KN$+$sGRB model. Gray is the full injected afterglow population; colored histograms are the LSST-detected, nonthermal-dominated events split into on-axis ($\theta_{\rm obs}\le\theta_{\rm core}$) and off-axis ($\theta_{\rm obs}>\theta_{\rm core}$) subsets, each normalized to unit area to compare shapes rather than rates. The detected nonthermal events are $1.89\%$ (on-axis) and $1.59\%$ (off-axis) of the injected population. The detected afterglows peak at $E_0\simeq6\times10^{49}$\,erg (on-axis) and $\simeq1\times10^{50}$\,erg (off-axis), with core angles concentrated near $\theta_{\rm core}\simeq25^\circ$ in both subsets.}
    \label{fig:sgrboverlay}
\end{figure*}

\subsection{Short Gamma-Ray Bursts}

The sGRB merger channel is normalized to a local rate of 63.6 events $\text{yr}^{-1}\text{ Gpc}^{-3}$ (\S \ref{sec:calibration}). We find an expected $\simeq3$ KN--sGRB events per year to be detectable, or $\simeq30$ across the decade-long survey. This is the most local of the three channels, extending only to a redshift of $z\simeq0.4$. As these events are rapid and dim, they are poorly sampled in the survey, with only $\simeq16\%$ recovered in at least five S/N$>5$ epochs and $\simeq4\%$ in ten or more. Similar to long-mergers, the well sampled light curves bias towards deep-drilling fields, which comprise $\simeq14\%$ of $N_5\geq10$ events (of all detected events, $\simeq2\%$ come from these dense-cadence observing fields). The majority of detected light curves remain multi-band ($\simeq83\%$) and, being local and fast-evolving, are almost all recovered early ($\simeq86\%$). Applying the same rapid-decay screen as for the long-merger channel (\S \ref{sec:longmerger}), we find $\simeq7\%$ of sGRB detections exhibit the fast, KN-like post-peak fading. Finally, we find $\simeq0.3$ events per year, or $\simeq3$ over the survey lifetime, coincide with a detectable prompt sGRB signal. The scarcity of serendipitous detections here establishes that KN science will rely on Target of Opportunity triggers via external detections of GWs or well-localized GRBs.

In contrast to the collapsars, whose detections are overwhelmingly thermal, the sGRB channel shows a more substantial afterglow contribution, with $\simeq72\%$ of detections KN-dominated and $\simeq28\%$ afterglow-dominated. The KN drives very local detections (\autoref{fig:combinedrates}), peaking at $z\simeq0.1$, while detections beyond $z\simeq0.2$ are increasingly afterglow-driven and extend to $z\simeq0.4$. The thermal KN here is fainter and faster than the collapsar SNe, and the afterglow shorter-lived and less energetic than in both the long collapsar and long merger. Even so, it roughly doubles the distance over which these systems can be recovered.

We plot jet properties $E_0$ and $\theta_{\rm core}$ of the nonthermal detected light curves against the full injected distribution in Figure~\ref{fig:sgrboverlay}, again separating the detected afterglows into on- and off-axis populations. As with the collapsars, more energetic jets are preferentially detected, shifting the observable population to higher energies by $\simeq0.8$ orders of magnitude in the median and the distribution peak by $\simeq0.7$ orders of magnitude. Off-axis afterglow energies concentrate toward the high end, peaking $\simeq2\times$ above the on-axis mode. Detections again bias towards wider jets (\autoref{fig:sgrboverlay}, middle panel), for which a larger range of viewing angles fall within or near the beam. The intrinsic jet angle sampling for the short burst population is not nearly as skewed to lower energy as in long bursts (\autoref{fig:lgrboverlay}). Consequently, neither on- nor off-axis recovered sGRB populations exhibit a prominent bias towards narrower jets. However, as seen in the collapsar population, detected afterglows favor viewing ratios just near the on/off axis cutoff (right panel).

\subsection{Comparison to other upcoming surveys}

LSST is one of multiple wide-field transient surveys which are anticipated to begin in the coming years. This includes two surveys within the Eric and Wendy Schmidt Observatory System: the upcoming Deep Synoptic Array \citep[DSA][]{hallinan_dsa-2000_2019} in the radio and Argus Array \citep{law_low-cost_2022} in the optical. \citet{freeburn_prospects_2026} predict expected detection rates of solely GRB afterglows for both of these surveys. Independent of any GRB trigger, they are forecasted to serendipitously recover of order $10^2$ lGRB afterglows per year ($\simeq 118$ in optical with Argus and $\simeq199$ in radio with DSA), well above the current afterglow discovery rate. Argus's minute-scale cadence allows for very early, pre-peak afterglow recovery. Specifically, $\simeq18\%$ of its detected afterglows detect at least one pre-peak epoch, and $\simeq71\%$ rely on 15-minute-cadence data. This early phase detection is not possible within LSST’s day-scale cadence. As these forecasts simulate the afterglow alone and use different rate calibrations, they cannot be directly compared to our reported joint SN-afterglow rates. However, we expect the capabilities of these surveys to be complementary to one another. LSST will reach deeper limits and extend over a broader wavelength range than Argus, recovering more thermal SN counterparts, while Argus's faster cadence will probe the early reverse-shock phase of afterglows.  

\section{Conclusion}\label{sec:conclusion}

We have predicted rates at which Rubin Observatory's LSST will detect the optical counterparts of three GRB progenitor channels---collapsar long GRBs, merger-driven long GRBs, and short GRBs---by jointly simulating their thermal (supernova or kilonova) and nonthermal (afterglow) emission and folding the resulting light curves through the survey's cadence and depth. Normalizing prompt detections to the observed Fermi-GBM rate, we predict LSST will detect $\simeq400$ collapsar, $\simeq3$ short-GRB, and $\simeq0.3$ merger-driven long-GRB counterparts per year. The large majority will be recovered through their thermal component.

Although promising, our rates reflect the events LSST will render \textit{detectable}, and not those it is necessarily ensured to identify. In many cases, dedicated spectroscopic follow-up as well as association with high-energy and GW triggers will be necessary for classifying and studying detected events. Given the volume of LSST detections, such a multi-messenger recovery pipeline should be implemented systematically. Our results here show that while lGRB detections (specifically collapsars) will be much more abundant than other classes, follow-up of the most nearby events ($z\lesssim0.1$) will prove incredibly valuable in identifying GRB-SNe and distinguishing potential long-merger events. Prioritizing deep, high-cadence Target of Opportunity follow-up on relevant GW and sGRB events (or, again, nearby lGRB events in which progenitor type may be discriminated) may be essential for recovering unambiguous detections and building our projected catalogs. The more rapid evolution timescales of these merger events furthermore warrant an automated procedure for spectroscopic follow-up.

With this in mind, LSST's capabilities open multiple pathways towards revolutionizing GRB science. With $\simeq$24 yearly afterglow-driven long-collapsar observations, our simulations predict that LSST can identify nearly the same number of afterglows as the existing global follow-up community does from high-energy monitors alone. In particular, the survey allows for the first major sample of off-axis, orphan afterglow candidates within the lGRB-collapsar demographic (see \S \ref{sec:collapsar}), while also collecting the largest independent sample of Ic-BL supernovae, opening a rich new dataset for each of these populations and the connections between them. Again, collecting these samples is contingent on developing methods to recover and classify given events. We emphasize that a real-time automated machine-learning classifier trained to identify these target populations will be necessary.  

In the collapsar GRB population, the survey provides a new avenue to derive jet properties solely via recovered rates analysis. Comparing rates of afterglow detections to that of thermal and overall detections can constrain jet opening-angles for the population, and, through the beaming it implies, the true volumetric rates of each system. Relative on- and off-axis rates will be especially informative here as they can trace the jet opening angle distribution directly. As afterglow catalogs are incomplete, afterglow modeling (\S \ref{subsec:afterglow}) relies on multiple assumptions about key properties across them. The empirically observed rates collected over the survey's span can test the credibility of these assumptions, as rates that diverge considerably from those derived in this work will translate directly into new constraints on parameter distributions and the subsequent cosmological rate evolution. For the merger populations, which are much more poorly recovered and sampled in LSST, this form of jet characterization will require dedicated spectroscopic follow-up programs.

With LSST compiling the largest independent sample of Ic-BL SNe in general, there is ample opportunity here to study the distinction between this overall class and the subset of GRB-SNe. Currently, whether these form discrete populations or instead occupy a continuum of engine-driven explosions is unclear \citep{cano_new_2013, ho_broad-lined_2020, corsi_search_2023, srinivasaragavan_optical_2024}.
The forecasted LSST populations will enable a more comprehensive discrimination of the populations and their overlapping features than ever before possible. If GRB-SNe do constitute a distinct subset of broad-lined SNe, LSST will allow better estimates of what fraction of such SNe are GRB producing, allowing constraints on the physical parameters that drive this distinction.

Similarly, we expect the expanded catalog of neutron star merger events to address major ambiguity in their overall rates and progenitor populations. Here, jet angle and rate constraints will be particularly informative in unifying the multi-messenger signatures of neutron star mergers and the volumetric rates we infer from each. On the GRB side, poor understanding of jet properties and cosmological rate evolution potentially amplify growing tension between merger rates derived from sGRBs, and those derived from GW observations \citep{fishbach_implications_2026, kunnumkai_wide_2026}. Better resolving these factors via optical observation can clarify, for example, whether the neutron-star merger and sGRB progenitor populations are fully coincident and thus have identical rates.

On the KN side, the LSST era introduces a new comprehensive opportunity to study KN diversity and rates, and in turn, their role in cosmological r-process enrichment. The existing sample of robust candidate KNe consists of $\simeq 10$ events, spanning 2 decades of observation \citep{rastinejad_uniform_2024}. Over its ten-year survey, LSST should recover $\simeq20$ KN--sGRB events through their thermal (kilonova) emission ($\simeq2.1\text{ yr}^{-1}$), of which $\simeq3$ are well sampled ($\geq5$ epochs with S/N$>5$). As most of these events only meet the threshold of 2 detected epochs ($N_5\geq2$), we caution that recovery and identification would be extremely challenging, and kilonova science in LSST will be heavily reliant on targeted follow-up campaigns. These numbers only reflect serendipitous detection within the default LSST observing strategy, and do not account for potential GW-triggered Target of Opportunity events, which would provide substantially better sampling, especially at rise and peak \citep{andreoni_rubin_2024}. Such targeted efforts will be essential for assembling a deeper, more complete population of KNe. 

With dedicated follow-up strategies and consistent association with high-energy and GW triggers, the Rubin era has the potential to shift the study of GRB counterparts from a follow-up-limited regime toward a systematic optical search. Our analysis does not account for thermal-dominated (i.e., SN/KN) light curves in which afterglow emission may still be recovered (or the converse), and future work may explore how well these components and their underlying parameters can be disentangled through light-curve analysis. Nor does it include Target of Opportunity \citep{margutti_target_2018, cowperthwaite_lsst_2019, andreoni_rubin_2024} observations, in which improved early and near-peak sampling of GRB- or GW-triggered events may amplify the scientific gains forecast here. Even without such targeted efforts, the survey's baseline yield alone substantially expands the optical GRB population, and LSST will ultimately reshape how we discover and study these events and their extreme progenitor systems.

\begin{acknowledgments}

The Villar Astro Time Lab acknowledges support through the David and Lucile Packard Foundation, the Research Corporation for Scientific Advancement (through a Cottrell Fellowship and Bridge Award) and the National Science Foundation under AST-2433718, AST-2407922 and AST-2406110. A.T is supported by the National Science Foundation Graduate Research Fellowship under Grant No. DGE 2140743 / DGE 2630152. I.A. is supported by the National Science Foundation award AST 2505775, NASA grant 24-ADAP24-0159, and Scialog award SA-LSST-2025-112b. This work is supported
by the National Science Foundation under Cooperative Agreement PHY-2019786 (the NSF AI Institute for
Artificial Intelligence and Fundamental Interactions).  

\end{acknowledgments} 

\newpage

\bibliography{bib}{}
\bibliographystyle{aasjournalv7}

\appendix

\begin{deluxetable*}{lcccccccccccc}[h]
\tablecaption{Expected LSST detection rates (yr$^{-1}$) by transient class and detection metric. \label{tab:rates}}
\tablewidth{0pt}
\tablehead{\colhead{Class} & \colhead{$\rho_0$} & \colhead{$N_{5}\!\ge\!1$} & \colhead{$N_{5}\!\ge\!2$} & \colhead{$N_{5}\!\ge\!5$} & \colhead{$N_{5}\!\ge\!10$} & \colhead{Early} & \colhead{$N_{5,g}\!\ge\!3$} & \colhead{Rise} & \colhead{Fall} & \colhead{$m_{\rm pk}\!<\!22$} & \colhead{Fast fade} & \colhead{Multi-band}}
\startdata
\textbf{Ic-BL $+$ lGRB} & 16.9 & 522 & 406 & 205 & 92.8 & 22.7 & 21.9 & 239 & 467 & 49.8 & \nodata & 354 \\
\quad \textit{nonthermal} & \nodata & 29.8 & 23.6 & 9.3 & 4.2 & 15.7 & 2.1 & 1.9 & 19.2 & 3.5 & \nodata & 20.3 \\
\quad\quad \textit{off-axis} & \nodata & 15.1 & 11.8 & 4.7 & 2.3 & 6.6 & 0.91 & 1.8 & 9.7 & 1.8 & \nodata & 10.3 \\
\hline
\textbf{KN $+$ sGRB} & 63.6 & 4.7 & 2.9 & 0.47 & 0.11 & 2.5 & 0.07 & 2.7 & 0.02 & 0.08 & 0.19 & 2.4 \\
\quad \textit{nonthermal} & \nodata & 1.2 & 0.80 & 0.14 & 0.04 & 0.68 & 0.03 & 0.53 & 0.02 & 0.04 & 0.08 & 0.68 \\
\quad\quad \textit{off-axis} & \nodata & 0.34 & 0.23 & 0.04 & 0.02 & 0.19 & 0.007 & 0.17 & 0.008 & 0.01 & 0.02 & 0.20 \\
\hline
\textbf{Merger $+$ lGRB} & 5.5 & 0.43 & 0.27 & 0.04 & 0.010 & 0.23 & 0.008 & 0.24 & 0.002 & 0.007 & 0.02 & 0.21 \\
\quad \textit{nonthermal} & \nodata & 0.13 & 0.09 & 0.02 & 0.005 & 0.07 & 0.005 & 0.06 & 0.002 & 0.004 & 0.009 & 0.07 \\
\quad\quad \textit{off-axis} & \nodata & 0.04 & 0.03 & 0.005 & 0.001 & 0.02 & 0.001 & 0.02 & 0.001 & 0.001 & 0.002 & 0.02 \\
\cutinhead{\textit{Individual component runs:}}
Ic-BL & 16.9 & 496 & 385 & 197 & 89.4 & 6.7 & 19.8 & 237 & 447 & 47.2 & \nodata & 336 \\
lGRB & 16.9 & 6.0 & 4.8 & 1.9 & 0.91 & 2.7 & 0.55 & 0.54 & 4.2 & 0.72 & \nodata & 4.2 \\
KN & 63.6 & 3.7 & 2.3 & 0.34 & 0.07 & 2.0 & 0.03 & 2.1 & 0.004 & 0.04 & 0.11 & 1.8 \\
sGRB & 63.6 & 0.55 & 0.39 & 0.08 & 0.03 & 0.32 & 0.02 & 0.004 & 0.28 & 0.02 & 0.05 & 0.32 \\
\enddata
\tablecomments{Each entry is the all-sky number of events per year satisfying the given metric, computed as $\int 4\pi\,\mathcal{R}(z)\,(dV_c/dz)\,\varepsilon(z)\,dz$, where $\varepsilon(z)$ is the metric efficiency from injection--recovery and $\mathcal{R}(z)$ is the volumetric rate (SFR-tracking for the collapsar rows Ic-BL/lGRB, BNS-merger for the KN/sGRB and Merger$+$lGRB rows). $\rho_0$ is the assumed local ($z=0$) volumetric rate in Gpc$^{-3}$\,yr$^{-1}$ to which each rate shape is normalized. 
\paragraph{}In the metric columns, $N_5$ refers to number of epochs with S/N$>$5 (with $N_{5,g}$ specifying the same in the $g$ band). \textit{Early} requires $\ge2$ epochs at S/N$>$5 within 3 rest-frame days of explosion. \textit{Rise} and \textit{Fall} specify $\ge3$ epochs at S/N$>$3 before peak and after peak, respectively. $m_{\rm pk}<22$ requires the peak brighter than 22 mag (also requiring $\ge10$ epochs at S/N$>$5). \textit{Fast fade} flags a rest-frame post-peak decline steeper than $0.3$ mag\,day$^{-1}$ at $>2\sigma$ in at least one band (KNe only). \textit{Multi-band} requires S/N$>$5 epochs in more than one filter. Indented \emph{nonthermal} rows give the subset of the combined model above whose optical peak is afterglow- (nonthermal-) dominated; the further-indented \emph{off-axis} rows are the nonthermal subset viewed outside the jet core ($\theta_{\rm obs} > \theta_{\rm core}$). Rows below \emph{Individual component runs} are the single-component simulations (SN/KN or GRB afterglow alone).}
\end{deluxetable*}

\begin{deluxetable*}{lccccccccccccc}[tb]
\tabletypesize{\footnotesize}
\tablecaption{Expected LSST detection rates (yr$^{-1}$) among events \emph{detectable by Fermi-GBM}, by transient class and detection metric. \label{tab:promptmetrics}}
\tablewidth{0pt}
\tablehead{\colhead{Class} & \colhead{$\rho_0$} & \colhead{$N_{5}\!\ge\!1$} & \colhead{$N_{5}\!\ge\!2$} & \colhead{$N_{5}\!\ge\!5$} & \colhead{$N_{5}\!\ge\!10$} & \colhead{Early} & \colhead{$N_{5,g}\!\ge\!3$} & \colhead{Rise} & \colhead{Fall} & \colhead{$m_{\rm pk}\!<\!22$} & \colhead{Late} & \colhead{Fast fade} & \colhead{Multi-band}}
\startdata
Ic-BL $+$ lGRB & 16.9 & 22.0 & 18.0 & 8.4 & 4.1 & 10.4 & 2.1 & 1.9 & 15.8 & 3.4 & 5.2 & \nodata & 16.0 \\
KN $+$ sGRB & 63.6 & 0.38 & 0.27 & 0.06 & 0.02 & 0.22 & 0.01 & 0.20 & 0.009 & 0.02 & \nodata & 0.03 & 0.23 \\
Merger $+$ lGRB & 5.5 & 0.09 & 0.06 & 0.01 & 0.004 & 0.05 & 0.003 & 0.04 & 0.002 & 0.003 & \nodata & 0.007 & 0.05 \\
\enddata
 \tablecomments{As Table~\ref{tab:rates}, but with the numerator restricted to events whose GRB prompt emission is detectable. Each entry is the all-sky number of prompt-detectable events per year that also satisfy the given metric, computed as $\int 4\pi\,\mathcal{R}(z)\,(dV_c/dz)\,\varepsilon(z)\,dz$ with the same volumetric rate $\mathcal{R}(z)$ and normalization $\rho_0$ (Gpc$^{-3}$\,yr$^{-1}$) as the parent class in Table~\ref{tab:rates}. The detected sample is defined by the $\ge2$ epochs at S/N$>$5. 
\paragraph{}New metrics: Late ($>14$ rest-frame days after explosion, any S/N$>$5 epoch); Fast fade (post-peak decline $>0.3$\,mag\,day$^{-1}$ at $>2\sigma$ in $\ge1$ band, rest frame; kilonovae only); Multi-band (S/N$>$5 epochs in $>1$ filter). \textit{Late} applies only to the lGRB-SN (collapsar) class, where a late detection traces the emerging supernova.}
\end{deluxetable*}

\end{document}